\pdfoutput=1
\newif\iffull
\fulltrue

\documentclass[11pt,twoside]{article}
\usepackage{xspace,fullpage,amsmath,amsthm,amssymb,amsfonts,boxedminipage,microtype,hyperref}
\usepackage{paralist}
\usepackage{bm}
\usepackage{bbm}
\usepackage{array}
\usepackage{multirow}
\usepackage{times}
\usepackage{graphicx}
\usepackage{mathtools}
\usepackage{float}
\usepackage{placeins}
\usepackage{subcaption}
\usepackage{booktabs}
\usepackage[ruled,vlined]{algorithm2e}
\DontPrintSemicolon

\usepackage{color}
\usepackage[style=alphabetic,backend=bibtex,maxbibnames=20,maxcitenames=6,giveninits=true,doi=false,url=true]{biblatex}
\newcommand*{\citet}[1]{\AtNextCite{\AtEachCitekey{\defcounter{maxnames}{2}}}\textcite{#1}}

\newcommand*{\citep}[1]{\cite{#1}}

\bibliography{rgm}
\DeclareFieldFormat[misc]{title}{\iffieldundef{eprint}{\mkbibemph{#1}}{\mkbibquote{#1\isdot}}}
\makeatletter

\providecommand{\R}{{\mathbb R}}

\providecommand{\E}{\mathop{\mathbf E}}
\providecommand{\Var}{\mathop{\mathbf{Var}}}
\providecommand{\pr}{\mathop{\mathbf{Pr}}}

\providecommand{\ve}{\varepsilon}
\providecommand{\ti} \tilde

\providecommand{\lam}{\lambda}
\providecommand{\de}{\delta}

\providecommand{\ignore}[1]{\relax}

\providecommand{\eat}[1]{}
\providecommand{\remove}[1]{}

\newtheorem{thm}{Theorem}[section]
\newtheorem{lem}[thm]{Lemma}

\newtheorem{cor}[thm]{Corollary}

\makeatother

\newcommand{\ZZ}{\mathbb{Z}}
\newcommand{\rd}{\mathsf{rd}}
\newcommand{\Nor}{\mathcal{N}}
\newcommand{\TV}{\mathsf{TV}}
\newcommand{\CGM}{\mathsf{CG}}
\newcommand{\RGM}{\mathsf{RG}}
\newcommand{\RRGM}{\mathsf{RRG}}
\newcommand{\rrd}{\mathsf{rrd}}

\newcommand{\om}{\omega}

\theoremstyle{definition}
\newtheorem{defnn}[thm]{Definition}

\theoremstyle{plain}

\newcommand{\vf}[1]{}
\newcommand{\kt}[1]{}

\begin{document}

\title{Rounding Suffices: Gaussian Noise Discretization and Sampling for Private Federated Learning}

\author{
Vitaly Feldman \\Apple \and Kunal Talwar \\ Apple
}
\maketitle

\begin{abstract}
In private federated learning, noisy batch gradients are typically formed by summing individual device updates via secure aggregation, with each party adding an independent share of the noise. Because secure aggregation operates over a finite group, the per-party noise must be discrete. It must also support tight privacy accounting in high dimensions and independent local generation so that the sum can be accounted for as a single mechanism. The continuous Gaussian satisfies the latter two requirements but is not discrete. Its standard replacement, the discrete Gaussian, matches the R\'enyi differential privacy bound of the continuous Gaussian, yet has no comparably useful known dominating pair under a general $\ell_2$ sensitivity bound and therefore does not preserve the accuracy of modern accounting for composition and subsampling.

We propose and analyze the \emph{rounded Gaussian mechanism} (RGM), which adds Gaussian noise to a real-valued query and rounds the result to the nearest point on a fixed public grid. By post-processing, coordinate-wise rounding retains the one-dimensional Gaussian dominating pair in every dimension at the original query sensitivity. Further, we prove that the sum of $n$ independently rounded noisy contributions satisfies the Gaussian privacy bound at scale $\sigma\sqrt n$ up to an additive loss in $\de$ of at most $4d(n-1)e^{-\pi^2\sigma^2/\kappa^2}$, where $d$ is the dimension, $\sigma$ is the per-party noise scale, and $\kappa$ is the grid step. Rounding introduces negligible bias and little additional variance on a fine grid. On the practical side, we design efficient samplers for RGM that sample the output grid index directly from a fixed number of random bits (using certified interval arithmetic via the \texttt{Arb} library), with a formal privacy analysis that bounds the privacy cost of truncation and numerical error. We give three on-the-fly samplers for real inputs and faster table and indexed variants for inputs on the grid. These samplers also avoid floating-point privacy vulnerabilities in centralized deployments.
\end{abstract}

\section{Introduction}
\label{sec:intro}

Private federated learning trains a machine learning model on data that stays on user devices while ensuring that the analyst's view satisfies differential privacy~\citep{DworkMNS:06}. Typically, each party adds a share of noise to its gradient and sends the result into a secure aggregation protocol~\citep{DKMMN06,Bonawitz17} so that the analyst observes only the sum. Because secure aggregation operates over a finite group, the real-valued gradients must be mapped to integer vectors (modulo a sufficiently large integer). The parties must generate their noise shares independently so that the aggregate satisfies the privacy guarantee. Gaussian noise is a natural starting point for this task since independent Gaussian random variables sum to a Gaussian. The Gaussian mechanism also supports tight numerical privacy accounting in high dimensions, giving strong privacy-utility tradeoffs under composition and amplification by sampling.

The Gaussian mechanism, however, is an idealization, as it is defined using a continuous
distribution while implementations run on finite-precision machines. Indeed, naive floating-point
implementations can release values from a set whose structure depends on the input, enabling
reconstruction attacks. This was first shown for the Laplace mechanism~\citep{Mironov12} and later
for the Gaussian mechanism and deployed libraries~\citep{JMRO22,HDHSH22}. A discrete alternative
both supplies the integer messages needed for secure aggregation and avoids these floating-point vulnerabilities, making discrete noise valuable in centralized settings as well.

The standard remedy is to replace the Gaussian by a discrete variant, most prominently the
discrete Gaussian~\citep{CKS20}. Its R\'enyi differential privacy (RDP) bound matches that of the
continuous Gaussian at the same scale and $\ell_2$ sensitivity, in any dimension, making it suitable for R\'enyi-based privacy accounting. However, modern numerical composition and amplification analyses rely on more information about a mechanism than its R\'enyi parameters. They depend on tight control of the privacy loss distribution, which in turn relies on a \emph{dominating pair} of distributions, that is, two distributions that bound how well an observer
can distinguish neighboring outputs~\citep{KJPH21,ZDW22,FS25,FS25b}. While a pair of one-dimensional Gaussians dominates the continuous Gaussian in every dimension, no comparably useful pair is known for the discrete Gaussian under a general $\ell_2$ sensitivity bound. Because the discrete Gaussian is not rotation invariant, its exact multivariate privacy profile~\cite[Theorem~15]{CKS20} depends on the full difference vector between neighboring query values rather than its $\ell_2$ norm.

This distinction affects how much noise an application needs even for a single release.
At $\ve=1$, calibrating the discrete Gaussian through its RDP (equivalently, zero-concentrated DP, or zCDP) bound
and the conversion to $(\ve,\de)$ in~\cite[Corollary~13]{CKS20} requires about $15\%$ more variance than the continuous Gaussian at $\de=10^{-6}$. Much of the gap comes from the conversion from RDP to $(\ve,\de)$ (see Section~\ref{sec:numbers}). The gap persists under sampling and composition used for DP-SGD. In $20$ DP-SGD settings from published papers, RDP accounting of the discrete Gaussian requires between $8\%$ and $59\%$ more variance than dominating-pair accounting of the continuous Gaussian (Appendix~\ref{sec:dpsgd}). Further, the known analyses of random allocation (also known as balls-and-bins sampling) rely on a dominating pair~\citep{FS25,FS25b}, and thus no valid accounting is known for the discrete Gaussian in this setting.

A discrete mechanism with the Gaussian dominating pair can instead use the more accurate composition
and sampling analyses directly. Therefore we ask whether there is a discrete version of the Gaussian mechanism that preserves both of its advantages, the tight accounting in high dimensions and the independent generation of the noise by the parties.

\subsection{Our contribution}
\label{sec:contrib}

In this work we show that rounding the output of the Gaussian mechanism to a fixed public grid
preserves both advantages, with an exponentially small loss in the distributed case. For a real
input $v$ and a public grid step $\kappa>0$, the \emph{rounded Gaussian mechanism} (RGM) adds
Gaussian noise $Z\sim\Nor(0,\sigma^2)$ to $v$ and rounds the sum to the nearest point of the grid
$\kappa\ZZ$. Formally, it releases
\[
  \RGM_{\sigma,\kappa}(v)=\kappa\,\rd\!\left(\frac{v+Z}{\kappa}\right),
\]
where $\rd(t)=\lfloor t+1/2\rfloor$. When $v$ lies on the grid, this reduces to $v+\kappa\,\rd(Z/\kappa)$, that is, adding classical rounded normal noise~\citep{Roy03}. For general real inputs, however, RGM is not an additive noise mechanism (the distribution of $\RGM_{\sigma,\kappa}(v)-v$ depends on the fractional part of $v/\kappa$). The important
quantity here is the noise scale in grid steps, $s=\sigma/\kappa$.

We first observe that rounding preserves the Gaussian guarantee by post-processing (a simple and well-known fact; see~\cite[Section~3.2]{CKS20} and~\cite[proof of Theorem~1]{Mironov12}). Specifically,
for every grid step, RGM on $\R^d$ inherits the one-dimensional Gaussian dominating pair
$(\Nor(0,\sigma^2),\Nor(\Delta,\sigma^2))$, where $\Delta$ is the $\ell_2$ sensitivity of the original query
(Theorem~\ref{thm:highdim}). Importantly, rounding after noise also avoids the sensitivity increase
that can arise from rounding a real input first. We also show that RGM is essentially unbiased (its bias falls off exponentially in $s^2$) and adds little variance on a sufficiently fine grid (about $0.5\%$ of the Gaussian variance
at the scale that meets $\ve=1$ and $\de=10^{-6}$ when the sensitivity is one grid step,
compared with about $15\%$ for the discrete Gaussian above). RGM achieves these guarantees without the input rounding and conditioning required for distributed discrete Gaussians~\citep{KLS21} (see Section~\ref{sec:bias} for the bias and variance bounds and Section~\ref{sec:numbers} for the numerical comparison).

Distributed generation presents a further difficulty. If each party adds noise and rounds locally,
summing the messages is no longer the same as rounding a Gaussian perturbation of the total, since even the way a fixed total is split among the parties can affect the output distribution. We show that this extra
dependence adds only an exponentially small term to $\de$.
Specifically, the aggregate of $n$ contributions, each with noise scale $\sigma$, satisfies
the Gaussian privacy bound at scale $\sigma\sqrt n$ with additive loss at most
$4d(n-1)e^{-\pi^2s^2}$ (Theorem~\ref{thm:dist}).

Our proof separates the Gaussian total from the residual that describes how the total is
split among the parties. Using smoothing bounds for Gaussians on lattices~\citep{MR07}, we show that
this residual, reduced modulo integer redistributions among the parties, is nearly independent of
the individual contributions. The same argument extends to other variants of rounding, such as unbiased randomized rounding
and nearest rounding to a publicly shifted grid. Combining this guarantee with Gaussian composition also extends it to unequal noise shares across parties (Corollary~\ref{cor:hetero}), for example when a single party tops up the noise after dropouts.

The main practical task is to turn this post-processing observation into a fast sampler with a valid
privacy guarantee. Because RGM acts independently on each coordinate, it suffices to sample scalar outputs. We show how to sample the output grid index directly from a bounded number of uniformly random bits, without first generating and adding a floating-point Gaussian. In
Sections~\ref{sec:practice} and~\ref{sec:sampler} we give a grid-selection recipe and three
on-the-fly samplers for real inputs, as well as faster lookup-table and indexed variants when the inputs lie on the grid. The correctness of all our samplers depends only on certified interval arithmetic.

We bound the privacy cost of truncation and numerical error in these samplers, both for centralized and
distributed releases and for adaptively chosen inputs
(Corollary~\ref{cor:sampler}). Thus we can account for these implementations with an ideal Gaussian
accountant and then add the sampling error to $\de$. In Section~\ref{sec:runtime} we
compare the implementations experimentally across noise scales.

\subsection{Related work}
\label{sec:related}

Our work relies on the standard model of private federated learning (see~\citep{KMA21} for a survey), in which the parties contribute high-dimensional vectors of finite-precision values and a secure aggregation protocol reveals only their sum~\citep{DKMMN06,Bonawitz17}. RGM requires nothing beyond such aggregation and thus can be used with any protocol in this model.

One line of research studies canonical noise distributions, that is, additive mechanisms that
satisfy a prescribed trade-off function~\citep{AV23,AD22}. In this setting, \citet{AR24} prove that rounded Gaussian noise minimizes every symmetric increasing loss among integer-valued additive noises with the Gaussian privacy profile at sensitivity one. Whereas that result concerns additive noise on integer inputs, our analysis covers real inputs, general sensitivity, high dimensions, and distributed generation. The closest recent work is the dithered Gaussian mechanism of \citet{KP26}, which also adds Gaussian noise before
discretizing real inputs, using a public random shift of the output grid to achieve exact unbiasedness with variance $\sigma^2+\kappa^2/12$. We instead use a fixed grid and bound the small residual bias. \citet{KP26} also bound the number of random bits needed to sample the dithered Gaussian mechanism, but the privacy analysis they give is for the ideal mechanism with exact real-valued arithmetic and does not cover the sampler. They leave integration with secure aggregation in federated learning to future work. In Section~\ref{sec:alternatives} we compare fixed-grid rounding with public dithering and unbiased randomized rounding.

Another line of work studies discrete noise for secure summation. \citet{KLS21} analyze distributed discrete Gaussian noise together with the rounding, conditioning, and rotation used for real-valued vectors, showing that a sum of discrete Gaussians is close to a single discrete Gaussian. Their error bound and ours decay at the same exponential rate, but ours
compares directly to the continuous Gaussian privacy guarantee (Appendix~\ref{sec:cmpdg}). Binomial, Skellam, and Poisson binomial mechanisms also exploit
distributions that behave well under summation~\citep{AST18,AKL21,COK22}, and the Skellam mixture mechanism handles real inputs by incorporating randomized input rounding into the privacy analysis~\citep{Bao22}.

Several works study privacy on finite computers and exact or certified noise sampling. \citet{BV18}, \citet{CSV25}, and \citet{Ghentiyala26} analyze finite-precision privacy and the number of random bits needed for private summation. For sampling itself, \citet{Karney16} samples the normal distribution with correctly rounded outputs, \citet{HDHSH22} certify inverse-transform sampling by refining intervals, and SampCert~\citep{SampCert25} provides mechanically verified samplers for discrete noise. For general distributions, \citet{SL25} construct exact samplers from numerical specifications (which for privacy still requires bounding the error between the specified and intended noise distributions). \citet{SFRM20Approx,SFRM20FLDR} optimize finite approximations and their expected random-bit consumption.

Public libraries for differential privacy take several of these routes. OpenDP~\citep{OpenDPLib} samples
the discrete Gaussian exactly on a fine grid, Tumult Core~\citep{TumultGaussian} uses interval refinement to round
continuous noise to a double, and Google's library~\citep{GoogleNoise20} approximates a Gaussian on a grid by a binomial
distribution and bounds the error in total variation, as our analysis does. We summarize these implementations
and compare them with our samplers in Appendix~\ref{sec:libraries}.

Work on generating secret noise inside multiparty computation~\citep{Keller24,Franzese25,FuWang26}
addresses related arithmetic questions but requires communication during sampling. Our samplers run
locally and can be used directly by a central curator or by parties that independently generate
their contributions before secure aggregation.

\section{Preliminaries}
\label{sec:prelim}

In this section we fix notation and recall the hockey-stick divergence, dominating pairs, the privacy profile of the continuous Gaussian mechanism, and the standard total-variation bound used to account for approximation error.

We write $\Phi$ and $\varphi$ for the standard normal cdf and density and $\TV$ for total variation
distance. We write $S\sim S'$ for neighboring datasets. Our general results apply to any neighboring relation; in our federated examples we use zero-out adjacency, which replaces one record with $0$. The sensitivity of a query
$q$ is $\sup_{S\sim S'}\|q(S)-q(S')\|_2$.

For $\gamma>0$, the hockey-stick divergence is
$H_\gamma(P\|Q)=\int(dP-\gamma dQ)_+=\sup_E[P(E)-\gamma Q(E)]$.
A mechanism $M$ is $(\ve,\de)$-DP if $H_{e^\ve}(M(S)\|M(S'))\le\de$ for every ordered pair of neighboring datasets $S\sim S'$. A pair $(P,Q)$ \emph{dominates} $M$ if it upper bounds these
divergences for every $\gamma>0$~\citep{ZDW22}.
We write $(P',Q')\preceq(P,Q)$
when a common randomized channel maps $P,Q$ to $P',Q'$. Such a channel proves domination by data
processing and may depend on the neighboring pair~\citep{Blackwell53}.

The continuous Gaussian mechanism $\CGM_\tau$ adds $\Nor(0,\tau^2I_d)$ to a query of sensitivity
$\Delta$. Its dominating pair is $\big(\Nor(0,\tau^2),\Nor(\Delta,\tau^2)\big)$, since the privacy
loss of a spherical Gaussian shift depends only on the norm of the shift.
Its privacy profile, with $\mu=\Delta/\tau$, is
\[
  \de_\mu(\ve)=\Phi\!\left(-\frac\ve\mu+\frac\mu2\right)
      -e^\ve\Phi\!\left(-\frac\ve\mu-\frac\mu2\right).
\]
The composition of Gaussian mechanisms with parameters $\mu_r$ has privacy profile at most $\de_\mu$ with
$\mu=\sqrt{\sum_r\mu_r^2}$.
More generally, domination allows the
Gaussian pair to be used in numerical composition and amplification analyses. The continuous
Gaussian mechanism is also $\rho$-zCDP~\citep{BS16} with $\rho=\mu^2/2$.

We also recall the following standard fact: changing the output distribution by a total variation bound of $\eta$ increases $\de$ by at most $(1+e^\ve)\eta$.
\begin{lem}[{\cite[Lemma~3.17]{DR14}}]\label{lem:tv}
If $\TV(M(S),\widetilde M(S))\le\eta$ for every $S$, then
$H_{e^\ve}(\widetilde M(S)\|\widetilde M(S'))
\le H_{e^\ve}(M(S)\|M(S'))+(1+e^\ve)\eta$ for every neighboring pair and every $\ve\in\R$.
\end{lem}

\section{The rounded Gaussian mechanism}
\label{sec:rgm}

In this section we define the rounded Gaussian mechanism and show that it inherits the dominating pair of the continuous Gaussian mechanism at the original query sensitivity. We then bound its bias and variance, discuss two exactly unbiased alternatives, and compare the noise required by RGM and the discrete Gaussian at a fixed privacy target.

\begin{defnn}[Rounded Gaussian mechanism]
For a grid step $\kappa>0$, $v\in\R$ and $Z\sim\Nor(0,\sigma^2)$, define
\begin{equation}\label{eq:rgm}
  \RGM_{\sigma,\kappa}(v)=\kappa\,\rd\!\left(\frac{v+Z}{\kappa}\right),\qquad \rd(t)=\lfloor t+1/2\rfloor.
\end{equation}
\end{defnn}

For vector queries we apply this rule independently to each coordinate. We write $s=\sigma/\kappa$
for the noise scale in grid steps and $\nu_s$ for the distribution of $\rd(Z/\kappa)$, the rounded normal
distribution of scale $s$ on the integers. We call $v$ an \emph{integer input} if it lies
on the grid, that is, if $v/\kappa\in\ZZ$. Note that on
integer inputs RGM adds $\kappa$ times an independent sample from $\nu_s$. Dividing inputs and outputs by $\kappa$ reduces RGM to rounding to the integers at noise scale $s$.

The following theorem, whose proof follows immediately by post-processing, shows that RGM inherits the
one-dimensional Gaussian dominating pair in every dimension.
\begin{thm}[Gaussian domination]\label{thm:highdim}\label{sec:highdim}\label{obs:pp}
Let $q:\mathcal D\to\R^d$ have $\ell_2$ sensitivity at most $\Delta>0$. For every grid step
$\kappa>0$, $\RGM_{\sigma,\kappa}$ applied to $q$ is dominated by
$\big(\Nor(0,\sigma^2),\Nor(\Delta,\sigma^2)\big)$. In particular, its privacy profile is at
most $\de_{\Delta/\sigma}$ and it is $\Delta^2/(2\sigma^2)$-zCDP.
\end{thm}

Thus we can use Gaussian composition and amplification bounds with the original query
sensitivity, whatever the grid step.%

On integer inputs at sensitivity one (in grid steps), rounded Gaussian noise is also optimal for every symmetric increasing loss among integer-valued additive noises with this privacy profile~\citep{AR24}.

\subsection{Bias and variance}
\label{sec:bias}

We now bound the bias and additional variance introduced by rounding. We state the bounds in grid units (that is, with $\kappa=1$, so $\sigma=s$) and defer the proof to Appendix~\ref{sec:varproof}.

\begin{lem}\label{lem:var}
Let $\om_s=e^{-2\pi^2s^2}$ and
$\beta_s=\om_s/[\pi(1-\om_s)]$. For every real $v$,
\begin{equation}\label{eq:bias}
 b_s(v):=\E[\RGM_{s,1}(v)]-v
  =\sum_{\ell\ge1}\frac{(-1)^\ell}{\pi\ell}
     e^{-2\pi^2\ell^2s^2}\sin(2\pi\ell v),
 \qquad |b_s(v)|\le\beta_s.
\end{equation}
For $s\ge2$, uniformly over $v$,
\begin{equation}\label{eq:varbound}
 \left|\Var(\RGM_{s,1}(v))-s^2-\frac1{12}\right|
 \le5s^2e^{-2\pi^2s^2}.
\end{equation}
In particular, $\beta_2<1.7\cdot10^{-35}$.
\end{lem}

Scaling back to original units, nearest rounding is unbiased on integer inputs by symmetry and has bias at most $\kappa\beta_s$ on real inputs (and at most $n\kappa\beta_s$ per coordinate when summing $n$ independently rounded shares). For $s\ge2$, its variance is within $5\kappa^2s^2e^{-2\pi^2s^2}$ of $\sigma^2+\kappa^2/12$, so both the bias and the variance overhead are negligible on a sufficiently fine grid.

\subsection{Exactly unbiased alternatives}
\label{sec:alternatives}

If exact unbiasedness is needed, we can replace nearest rounding by unbiased randomized rounding.
Specifically, we write $\rrd(t;R)=\lfloor t+R\rfloor$ for $R\sim\mathrm{Unif}[0,1)$, independent of
the Gaussian, and let $\RRGM_{\sigma,\kappa}(v)=\kappa\,\rrd((v+Z)/\kappa;R)$. This randomized RGM
(RRGM) has mean $v$, inherits Gaussian privacy by post-processing, and satisfies the same
distributed generation property (Section~\ref{sec:dist}). Its variance is within $\kappa^2e^{-2\pi^2s^2}/6$ of
$\sigma^2+\kappa^2/6$ (Appendix~\ref{sec:varproof}). However, RRGM is harder to sample directly because its cdf in grid units is the integral $\int_k^{k+1}\Phi((x-v/\kappa)/s)\,dx$, whereas nearest rounding requires only a single Gaussian cdf evaluation.%

\paragraph{Public dithering.}\label{rem:dither}
Public dithering~\citep{KP26} also achieves exact unbiasedness, with variance $\sigma^2+\kappa^2/12$. In one dimension it releases $\kappa\big(\rd((v+Z)/\kappa-D)+D\big)$ for a public shift $D\sim\mathrm{Unif}[0,1)$, where unbiasedness averages over $D$ and privacy holds conditional on $D$. In a federated setting, parties can send the integer parts through secure aggregation, but the analyst must track and add back the sum of the participating parties' dithers. This requires aggregating the dithers separately from the integer parts, which changes the aggregation pipeline and increases communication. Fixed-grid nearest rounding avoids this bookkeeping at the cost of the exponentially small bias in~\eqref{eq:bias}, and it can be used without modification with any secure aggregation protocol for integer inputs.

\begin{table}[!htbp]\centering\small
\renewcommand{\arraystretch}{1.15}
\begin{tabular}{llll}
\toprule
mechanism & input / output grid & variance & bias\\
\midrule
continuous Gaussian & real / real & $\sigma^2$ & $0$\\
RGM & real / fixed & $\approx\sigma^2+\kappa^2/12$ & $\le\kappa\beta_s$\\
RRGM & real / fixed & $\approx\sigma^2+\kappa^2/6$ & $0$\\
dithered Gaussian~\citep{KP26} & real / shifted & $\sigma^2+\kappa^2/12$ & $0$\\
discrete Gaussian~\citep{CKS20} & integer / fixed & $<\sigma^2$ & $0$\\
\bottomrule
\end{tabular}
\caption{Mechanisms with noise scale $\sigma$ and grid step $\kappa$. RGM's bias bound is uniform
over real inputs and is zero on integer inputs.}
\label{tab:alt}
\end{table}

\subsection{Comparison with the discrete Gaussian}
\label{sec:numbers}
In Table~\ref{tab:alt} we compare the mechanisms at the same noise scale and grid step. Here the discrete Gaussian has the smallest variance, but the differences are minor unless $s$ is small (Figure~\ref{fig:varsigma}, Appendix~\ref{sec:varproof}). Rounding increases RGM's variance by a factor of about $1+1/(12s^2)$ (Lemma~\ref{lem:var}), that is, by less than $1\%$ for $s\ge3$.

\begin{figure}[H]\centering
\includegraphics{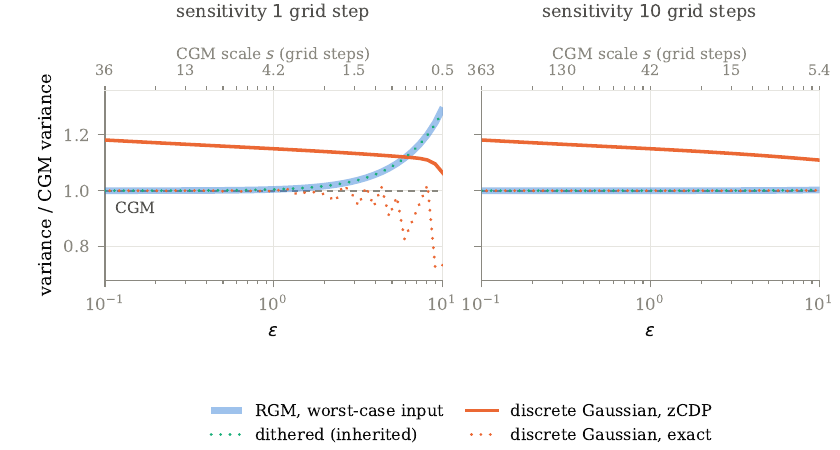}
\caption{Variance at a target $(\ve,\de)$ with $\de=10^{-6}$ when the sensitivity is one grid step (left) and $10$ grid steps (right),
divided by the variance of the continuous Gaussian. RGM and dithering use the Gaussian privacy
profile, and the RGM curve is an upper bound on its variance for every real input. The two discrete Gaussian curves use its
dimension-independent zCDP bound (solid, converted to $(\ve,\de)$
\citep{CKS20}) and its exact scalar privacy profile (dotted). The top axis
shows the scale $s$ of the continuous Gaussian in grid steps.}
\label{fig:varepsdelta}
\end{figure}

At a fixed privacy target ($\de=10^{-6}$, Figure~\ref{fig:varepsdelta}), the comparison depends on privacy accounting. RGM and dithering inherit the continuous Gaussian profile, and thus they use the same scale and their only cost is the rounding variance. For the discrete Gaussian, we convert its dimension-independent zCDP bound to $(\ve,\de)$ via~\cite[Corollary~13]{CKS20}. At sensitivity one grid step and $\ve=1$ ($s\approx4.2$), RGM adds about $0.5\%$ variance compared with about $15\%$ for the discrete Gaussian. On this grid, $s$ decreases as $\ve$ grows, and thus RGM's rounding overhead rises from under $2\%$ for $\ve\le2$ to about $30\%$ at $\ve=10$ ($s\approx0.5$), exceeding the discrete Gaussian's overhead above $\ve\approx6$. Using a finer grid (smaller $\kappa$) leaves RGM's privacy guarantee unchanged (Theorem~\ref{thm:highdim}) while increasing $s=\sigma/\kappa$ (see Section~\ref{sec:practice} for choosing $\kappa$). For instance, when the sensitivity is $10$ grid steps, RGM's overhead stays below $0.3\%$ for all $\ve\le10$, whereas the discrete Gaussian still requires $11\%$--$18\%$ more variance.

Because the discrete Gaussian's overhead stems from its accounting (chiefly converting zCDP to $(\ve,\de)$), refining the grid does not reduce it. Using the exact scalar privacy profile substantially lowers this cost (dotted curves), which suffices for compositions of scalar sensitivity-$1$ counting queries~\citep{SSW24}. Under a general $\ell_2$ sensitivity bound in arbitrary dimension, however, the exact multivariate profile depends on the full difference vector between neighboring query values rather than only its $\ell_2$ norm~\cite[Theorem~15]{CKS20}.

This gap persists in DP-SGD, where noise is added at each step to the summed clipped gradients of a Poisson-subsampled batch. Across $20$ published DP-SGD settings~\citep{FS26} (Appendix~\ref{sec:dpsgd}), the discrete Gaussian requires $8\%$--$59\%$ more variance than RGM (median $12\%$). Because the continuous, discrete, and rounded Gaussian distributions have nearly the same shape, the variance needed at a fixed privacy target captures their effect on training utility.

\FloatBarrier
\section{Distributed generation}
\label{sec:dist}

In this section we analyze distributed noise generation, where each party adds Gaussian noise to its contribution and rounds locally while the analyst observes only the sum. We show that this sum satisfies the Gaussian privacy bound at scale $\sigma\sqrt n$ up to an additive loss in $\de$ that decays exponentially in $s^2$, where $s=\sigma/\kappa$ is the per-party noise scale in grid steps. We also show that the loss composes additively across repeated releases and that the guarantee extends to publicly shifted grids and unequal noise shares across parties (such as topping up noise after dropouts). Finally, we show how to choose the grid step in federated aggregation to balance accuracy, privacy loss, and message size.

\subsection{Privacy analysis}

Formally, we consider $n$ parties with contributions $v_i(S)\in\R^d$ and assume that
$q(S)=\sum_i v_i(S)$ has sensitivity at most $\Delta>0$. Each party adds independent
$\Nor(0,\sigma^2I_d)$ noise and rounds its noisy contribution to the grid $\kappa\ZZ^d$. The analyst
observes only
\begin{equation}\label{eq:agg}
  Y=\sum_{i=1}^n Q(v_i(S)+Z_i),\qquad Z_i\sim\Nor(0,\sigma^2I_d),
\end{equation}
where $Q(x)=\kappa\,\rd(x/\kappa)$, applied coordinate-wise, for RGM. More generally, our result applies to any (possibly randomized) \emph{shift-equivariant} rounding rule $Q:\R\to\kappa\ZZ$, meaning that $Q(x+\kappa z)\overset{d}{=}Q(x)+\kappa z$ for all $x\in\R$ and $z\in\ZZ$, applied independently across parties and coordinates (covering both nearest rounding and unbiased randomized rounding). All Gaussian randomness is
independent across parties and coordinates. We keep the number of noise shares fixed when comparing
neighboring datasets; under zero-out adjacency, the zeroed-out contribution retains its noise share.

Without local rounding, $Y$ would be a Gaussian perturbation of $q(S)$ and its privacy would
depend only on the sensitivity of $q$. Rounding each contribution separately can make $Y$ depend
on the individual $v_i$ as well. We now bound the privacy cost of this extra dependence.

\begin{thm}[Distributed Gaussian domination]\label{thm:dist}\label{thm:rrgmdist}
Let $n,d\ge1$, $\sigma,\kappa,\Delta>0$, and let $Q:\R\to\kappa\ZZ$ be any (possibly randomized) shift-equivariant rounding rule applied independently across parties and coordinates. Suppose $M$ releases~\eqref{eq:agg}, where $q(S)=\sum_{i=1}^n v_i(S)\in\R^d$ has $\ell_2$ sensitivity at most $\Delta$ and $Z_i\sim\Nor(0,\sigma^2I_d)$ are independent across parties. Write $\tau=\sigma\sqrt n$, $\mu=\Delta/\tau$, $s=\sigma/\kappa$,
and
\[
  \eta_{n,s}=\min\{1,4(n-1)e^{-\pi^2s^2}\}.
\]
For every neighboring pair $S_0,S_1$, there are distributions $D_0,D_1,E_0,E_1$ and
$\eta\in[0,\min\{1,d\eta_{n,s}\}]$ such that
\begin{equation}\label{eq:contam}
 M(S_b)=(1-\eta)D_b+\eta E_b\quad(b=0,1),\qquad
 (D_0,D_1)\preceq\big(\Nor(0,\tau^2),\Nor(\Delta,\tau^2)\big).
\end{equation}
In particular, for every $\ve\in\R$,
\begin{equation}\label{eq:distbound}
 H_{e^\ve}(M(S_0)\|M(S_1))\le\de_\mu(\ve)+d\eta_{n,s}.
\end{equation}
\end{thm}

Theorem~\ref{thm:dist} states that, after discarding probability at most $d\eta_{n,s}$ from each of
the two neighboring output distributions, the remaining pair is dominated by the Gaussian pair at
scale $\tau$, so the extra loss adds directly to $\de$. For $n=1$ we have $\eta_{1,s}=0$, recovering Theorem~\ref{thm:highdim}. Equivalently, with $\bar\eta=\min\{1,d\eta_{n,s}\}$, the mechanism $M$ is dominated by a single pair $(P_0,P_1)$ obtained by mixing $\Nor(0,\tau^2)$ and $\Nor(\Delta,\tau^2)$ (weight $1-\bar\eta$) with point masses on two distinct failure symbols $\bot_0,\bot_1\notin\R$ (weight $\bar\eta$), respectively. (As with domination generally, the post-processing channel from $(P_0,P_1)$ to $(M(S_0),M(S_1))$ may depend on the neighboring pair.) Using this mixture representation avoids the $1+e^\ve$ factor of a total-variation bound (Lemma~\ref{lem:tv}) and charges at most $\bar\eta$ directly to $\de$. Moreover, because $(P_0,P_1)$ is independent of the neighboring datasets, repeated (even adaptive) releases compose directly as Gaussians up to the probability of ever observing a failure symbol. When release $r$ has failure bound $a_r$, this extra loss in $\de$ is at most $1-\prod_r(1-a_r)\le\sum_r a_r$.

To prove Theorem~\ref{thm:dist}, we analyze each coordinate separately by splitting the $n$ noisy party contributions into their Gaussian sum (which depends on the dataset only through the query total) and an independent zero-sum residual (which records how the total is split among the parties). Because integer redistributions among the parties leave the rounded sum unchanged in distribution, the output depends on the residual only modulo the zero-sum integer lattice. Lattice smoothing shows that this wrapped residual is nearly independent of the individual contributions, allowing us to replace it with a dataset-independent component shared by neighboring datasets and then combine the $d$ independent coordinates.

Formally, by rescaling all contributions, noise, and outputs by $1/\kappa$ (which preserves $\mu$ and $s$), we assume without loss of generality that $\kappa=1$, so $\sigma=s$, $\tau=s\sqrt n$, and $Q:\R\to\ZZ$ satisfies $Q(x+z)\overset{d}{=}Q(x)+z$ for all $z\in\ZZ$. For a single coordinate, let $X\in\R^n$ be the vector of noisy party contributions and decompose it orthogonally onto $\operatorname{span}(\mathbf1)$ and its $(n-1)$-dimensional orthogonal complement $H:=\{u\in\R^n:\langle u,\mathbf1\rangle=0\}$:
\begin{equation}\label{eq:split}
 T=\sum_{i=1}^n X_i,\qquad U=X-\frac Tn\mathbf1\in H.
\end{equation}
When $X\sim\Nor(a,s^2I_n)$ is an isotropic Gaussian, these orthogonal projections $T$ and $U$ are independent, with $T\sim\Nor(\sum_{i=1}^n a_i,ns^2)$ and $U\sim\Nor_H(a-\frac1n(\sum_{i=1}^n a_i)\mathbf1,s^2I_H)$, where $\Nor_H(h,s^2I_H)$ denotes the isotropic Gaussian on $H$ with mean $h$ and variance $s^2$ in every unit direction of $H$.

Next, let $\Lambda=H\cap\ZZ^n$ be the lattice of integer zero-sum redistributions (the root lattice $A_{n-1}$~\citep{conway1998sphere}). For every $t\in\R$, $u\in H$, and $z\in\Lambda$, shift-equivariance and independence of $Q$ across parties together with $\sum_{i=1}^n z_i=0$ yield
\begin{equation}\label{eq:Ainv}
  \sum_{i=1}^n Q\!\left(\frac tn+u_i+z_i\right)
  \overset{d}{=} \sum_{i=1}^n \left(Q\!\left(\frac tn+u_i\right)+z_i\right)
  = \sum_{i=1}^n Q\!\left(\frac tn+u_i\right).
\end{equation}
Thus, conditioned on $T=t$, the distribution of the rounded sum depends on $U$ only through its coset $U\bmod\Lambda$ on the torus $H/\Lambda$. We first show that this
reduced residual is nearly independent of its mean.

\begin{lem}[Wrapped Gaussian residual]\label{lem:smooth}
For $h\in H$ let $\Gamma_h$ denote the distribution on the torus $H/\Lambda$ of $U\bmod\Lambda$ with
$U\sim\Nor_H(h,s^2I_H)$. Then for all $h,h'\in H$,
\[
  \TV\big(\Gamma_h,\Gamma_{h'}\big)\ \le\ \eta_{n,s},
\]
where $\eta_{n,s}$ is as in Theorem~\ref{thm:dist}.
\end{lem}

\begin{proof}
For $n=1$ there is no residual and therefore we can assume that $n\ge2$. We denote $r=n-1$. The $r$th successive minimum $\lam_r(\Lambda)$ is the smallest radius containing $r$ linearly independent vectors of $\Lambda$. Because the $r$ vectors $e_i-e_n$ ($i<n$) are linearly independent elements of $\Lambda$ of norm $\sqrt2$, we have $\lam_r(\Lambda)\le\sqrt2$.

In the Gaussian normalization of~\citep{MR07} ($\rho_\alpha(x)=e^{-\pi\|x\|^2/\alpha^2}$), our Gaussian $\Nor_H(h,s^2I_H)$ has parameter $\alpha=\sqrt{2\pi}\,s$. By the lattice smoothing bounds~\cite[Lemmas~3.3 and~4.1]{MR07}, for any $\theta>0$, a Gaussian of this parameter reduced modulo $\Lambda$ is within $\theta/2$ of uniform on $H/\Lambda$ in total variation whenever
\[
 \sqrt{2\pi}\,s\ge\lam_r(\Lambda)\sqrt{\log(2r(1+1/\theta))/\pi}.
\]
Since $\lam_r(\Lambda)\le\sqrt2$, this condition holds whenever $\pi^2s^2\ge\log(2r(1+1/\theta))$. If $e^{\pi^2s^2}\ge4r$, we may take
\[
 \theta=\frac{2r}{e^{\pi^2s^2}-2r}\le4re^{-\pi^2s^2}.
\]
Both $\Gamma_h$ and $\Gamma_{h'}$ are then within $\theta/2$ of uniform and therefore, by the triangle inequality, their
distance is at most $\theta$. If $e^{\pi^2s^2}<4r$, the claimed bound is the trivial bound $1$.
\end{proof}

\begin{proof}[Proof of Theorem~\ref{thm:dist}]
Let $S_0$ and $S_1$ be a neighboring pair of datasets. As above, we assume without loss of generality that $\kappa=1$, so $\sigma=s$ and $\tau=s\sqrt n$.

We first analyze a single coordinate $j\in\{1,\dots,d\}$; for readability we suppress the index $j$ on intermediate vectors. For $b\in\{0,1\}$, let $a_b=(v_{1j}(S_b),\dots,v_{nj}(S_b))\in\R^n$ be the vector of party contributions in coordinate $j$, with sum $q_j(S_b)=\sum_{i=1}^n a_{bi}$ and zero-sum projection $h_b=a_b-\frac{q_j(S_b)}n\mathbf1\in H$. Applying~\eqref{eq:split} to the noisy vector $X_b\sim\Nor(a_b,s^2I_n)$ yields independent random variables
\[
 T_b\sim\Nor\big(q_j(S_b),ns^2\big),\qquad U_b\sim\Nor_H(h_b,s^2I_H).
\]
Let $\eta_j=\TV(\Gamma_{h_0},\Gamma_{h_1})$, where $\Gamma_{h_b}$ is the distribution of $U_b\bmod\Lambda$; by Lemma~\ref{lem:smooth}, $\eta_j\le\eta_{n,s}$. By the standard total-variation mixture decomposition, $\Gamma_{h_0}$ and $\Gamma_{h_1}$ share a common component $\Gamma$ of weight $1-\eta_j$:
\[
 \Gamma_{h_b}=(1-\eta_j)\Gamma+\eta_j\Gamma'_b \qquad(b\in\{0,1\})
\]
for some distributions $\Gamma'_0,\Gamma'_1$ on $H/\Lambda$.

Using this shared component, define a randomized channel $K_j$ that, on input $t\in\R$, draws a coset $u+\Lambda\sim\Gamma$ (independently of $t$) and outputs $\sum_{i=1}^n Q(t/n+u_i)$. By~\eqref{eq:Ainv}, the output distribution does not depend on the choice of representative $u$ of the coset. Because $T_b$ and $U_b$ are independent, the $j$-th coordinate of $M(S_b)$ has distribution
\[
 (1-\eta_j)\,K_j\!\big(\Nor(q_j(S_b),ns^2)\big)+\eta_j E_{bj}
\]
for some distribution $E_{bj}$ (specifically, the output when the residual coset is drawn from $\Gamma'_b$ instead of $\Gamma$).

We now combine all $d$ coordinates. Because the noise and rounding are independent across coordinates, the joint output $M(S_b)$ uses the shared residual component in every coordinate simultaneously with probability $1-\eta:=\prod_{j=1}^d(1-\eta_j)$. Note that $\eta\in[0,1]$, and by a union bound (or Bernoulli's inequality),
\[
 \eta=1-\prod_{j=1}^d(1-\eta_j)\le\sum_{j=1}^d\eta_j\le d\eta_{n,s},
\]
so $\eta\in[0,\min\{1,d\eta_{n,s}\}]$ (with $\eta=0$ when $n=1$). Conditioned on every coordinate using its shared component, the output has distribution
\[
 D_b=\left(\bigotimes_{j=1}^d K_j\right)\!\big(\Nor(q(S_b),ns^2I_d)\big),
\]
so $M(S_b)=(1-\eta)D_b+\eta E_b$ for the conditional distribution $E_b$ of $M(S_b)$ on the complementary event (arbitrary if $\eta=0$).

Since $\|q(S_1)-q(S_0)\|_2\le\Delta$ and $\tau^2=ns^2$, spherical symmetry of the Gaussian mechanism gives $\big(\Nor(q(S_0),ns^2I_d),\Nor(q(S_1),ns^2I_d)\big)\preceq\big(\Nor(0,\tau^2),\Nor(\Delta,\tau^2)\big)$. Applying the common post-processing channel $\bigotimes_{j=1}^d K_j$ yields $(D_0,D_1)\preceq\big(\Nor(0,\tau^2),\Nor(\Delta,\tau^2)\big)$, proving~\eqref{eq:contam}. Finally, by joint convexity of the hockey-stick divergence and $H_{e^\ve}(E_0\|E_1)\le1$,
\[
 H_{e^\ve}(M(S_0)\|M(S_1))
 \le (1-\eta)H_{e^\ve}(D_0\|D_1)+\eta H_{e^\ve}(E_0\|E_1)
 \le (1-\eta)\de_\mu(\ve)+\eta
 \le \de_\mu(\ve)+d\eta_{n,s},
\]
giving~\eqref{eq:distbound}.
\end{proof}

\paragraph{Publicly shifted grids.}
Theorem~\ref{thm:dist} also covers publicly shifted grids (such as public dithering), since we can condition on the shifts, subtract them from the real inputs before applying the theorem, and add back the total shift after summation.

\paragraph{Dropouts and collusion.}
As for distributed generation of continuous Gaussian noise, parties that drop out or collude with the analyst only reduce the number of parties whose noise protects the sum. Parties that drop out add no noise, and the analyst can subtract the messages of colluding parties. Thus Theorem~\ref{thm:dist} applies with $n$ replaced by the number of honest parties that complete the protocol.

\paragraph{Unequal noise shares.}
Theorem~\ref{thm:dist} assumes that all parties use the same noise scale $\sigma$, but in practice parties may add noise shares of different scales on the same grid. For example, if $k$ parties contribute with noise scale $\sigma$ and $m\ge1$ parties drop out, an additional party can top up the noise with a single sample from $\RGM_{\sigma\sqrt m,\kappa}(0)$ instead of simulating $m$ separate shares. The sum then combines $k+1$ parties with unequal noise scales ($\sigma$ for the $k$ parties and $\sigma\sqrt m$ for the top-up party). The following corollary extends Theorem~\ref{thm:dist} to arbitrary fixed per-party scales $\sigma_i$: the aggregate Gaussian variance is $\sum_{i=1}^n\sigma_i^2$, while the additive loss in $\de$ is governed by the smallest scale $\min_i\sigma_i$. Applied to the top-up example (where $n=k+1$ and $\min_i\sigma_i=\sigma$ since $m\ge1$), it gives the Gaussian privacy bound at aggregate scale $\sigma\sqrt{k+m}$ with an additive loss in $\de$ of at most $4dk e^{-\pi^2s^2}$ (where $s=\sigma/\kappa$).

\begin{cor}[Unequal noise scales]\label{cor:hetero}
Suppose that in Theorem~\ref{thm:dist} party $i$ uses noise $Z_i\sim\Nor(0,\sigma_i^2I_d)$,
where the scales $\sigma_i>0$ are fixed independently of the dataset. Then the conclusions
of Theorem~\ref{thm:dist} hold with $\sigma=\min_i\sigma_i$,
$s=\sigma/\kappa$, $\tau^2=\sum_{i=1}^n\sigma_i^2$, and $\mu=\Delta/\tau$.
\end{cor}

\begin{proof}
We split off each party's excess variance $r_i=\sigma_i^2-\sigma^2\ge0$ and allocate
sensitivity in proportion to variance. For the analysis, consider a two-stage mechanism that first releases
\[
  W_i=\frac{r_i}{\tau^2}q(S)+G_i,\qquad G_i\sim\Nor(0,r_iI_d)
  \quad (i=1,\ldots,n),
\]
where the $G_i$ are independent (with $W_i=0$ when $r_i=0$). Given $W_1,\ldots,W_n$, the second stage runs the mechanism of
Theorem~\ref{thm:dist} with fresh independent noise $Z'_i\sim\Nor(0,\sigma^2I_d)$ and party contributions
\[
  v_i(S)+W_i-\frac{r_i}{\tau^2}q(S)=v_i(S)+G_i.
\]
Since $G_i+Z'_i\sim\Nor(0,(r_i+\sigma^2)I_d)=\Nor(0,\sigma_i^2I_d)$ independently across parties and each party rounds only once, the second-stage output $Y$ has the desired distribution.

Because $\sum_{i=1}^n r_i=\tau^2-n\sigma^2$, for any fixed realization $W_i=w_i$ ($i=1,\ldots,n$) the aggregate query of the second stage is
\[
  \sum_{i=1}^n\left(v_i(S)+w_i-\frac{r_i}{\tau^2}q(S)\right)
  =\frac{n\sigma^2}{\tau^2}q(S)+\sum_{i=1}^n w_i,
\]
which has $\ell_2$ sensitivity at most $(n\sigma^2/\tau^2)\Delta$. Conditioned on $W_1=w_1,\ldots,W_n=w_n$, Theorem~\ref{thm:dist} therefore dominates $Y$ by a mixture pair (independent of $w_1,\ldots,w_n$ and the neighboring datasets) with failure probability $\bar\eta=\min\{1,d\eta_{n,s}\}$ and Gaussian parameter $(n\sigma^2\Delta/\tau^2)/(\sigma\sqrt n)=\sqrt n\,\sigma\Delta/\tau^2$. Meanwhile, each $W_i$ is a Gaussian mechanism with parameter $\sqrt{r_i}\,\Delta/\tau^2$ (and failure probability $0$). By the adaptive composition remark following Theorem~\ref{thm:dist}, the joint release $(W_1,\ldots,W_n,Y)$ is dominated by a mixture pair with failure probability $\bar\eta$ and a Gaussian component of squared parameter
\[
  \sum_{i=1}^n\frac{r_i\Delta^2}{\tau^4}
  +\frac{n\sigma^2\Delta^2}{\tau^4}
  =\frac{\Delta^2}{\tau^2}=\mu^2.
\]
Discarding the auxiliary releases $W_1,\ldots,W_n$ preserves this domination by post-processing; applying the resulting channel separately to the Gaussian and failure components of the dominating pair yields~\eqref{eq:contam} (with $\eta=\bar\eta$) and~\eqref{eq:distbound}.
\end{proof}

\subsection{Choosing the grid step}
\label{sec:practice}

We now use the analysis above to choose the grid step $\kappa$ for federated aggregation of real-valued vectors, balancing distributed privacy loss (Theorem~\ref{thm:dist}), rounding error (Lemma~\ref{lem:var}), and integer message size. Suppose each of $n$ parties clips its contribution to $\ell_2$ norm $C$, and let $\tau$ be the target standard deviation of the aggregate Gaussian noise, so the per-party scale is $\sigma=\tau/\sqrt n$. Choosing
the number $s$ of grid steps per party's noise standard deviation sets the public grid step to
$\kappa=\sigma/s=\tau/(s\sqrt n)$.
Each party $i$ samples, for each coordinate $j$, the grid index of $\RGM_{\sigma,\kappa}(v_{ij})$ using
the methods in Section~\ref{sec:sampler}, and sends the resulting integers to a secure aggregator.
The analyst decodes the sum and multiplies it by $\kappa$. In a federated implementation,
the aggregation is typically done over $\mathbb{F}_p$ for a $p$ chosen large enough to avoid wraparound, so we treat the aggregation as exact integer summation.

With zero-out sensitivity $C$, Theorem~\ref{thm:dist} applies with $\mu=C/\tau$ and adds $d\eta_{n,s}$ to $\de$. We denote by $\widehat q$ the decoded sum, write
$\mathrm{MSE}_j$ for the mean squared error of its $j$-th coordinate, and assume that $s\ge2$. By the
independence of the noise shares and Lemma~\ref{lem:var} (using $\tau^2=n\kappa^2s^2$), we have
\[
 \|\E[\widehat q]-q(S)\|_\infty\le n\kappa\beta_s=\frac{\sqrt n\,\beta_s}{s}\,\tau,\qquad
 \left|\frac{\mathrm{MSE}_j}{\tau^2}-\left(1+\frac1{12s^2}\right)\right|
 \le 5e^{-2\pi^2s^2}+\frac{n\beta_s^2}{s^2}.
\]
Thus the relative variance overhead over continuous Gaussian noise is about $1/(12s^2)$, and both the bias and the distributed privacy loss $d\eta_{n,s}$ decay exponentially in $s^2$. Even a modest per-party scale makes all three costs small: at $s=3$, the variance overhead is below $1\%$ ($1/(12s^2)\approx0.93\%$), the bias is negligible, and for $d=10^6$ and $n=10^4$ we have $d\eta_{n,s}\approx1.1\cdot10^{-28}$. On the other hand, increasing $s$ shrinks $\kappa$ and enlarges the integer coordinates in proportion to $C/\kappa=s\sqrt n\,(C/\tau)$, which increases the modulus $p$ needed to avoid wraparound (and, for table samplers, the number of precomputed table entries, $O(s\sqrt L)$, in Section~\ref{sec:table}).

For comparison, rounding the inputs to the grid before adding noise creates a different trade-off.
Nearest rounding of the inputs can bias the aggregate by as much as $n\kappa/2$ in each
coordinate and enlarges the norm bound by $\kappa\sqrt d/2$; rounding coordinates toward zero preserves the $\ell_2$ norm bound at the cost of a coordinate-wise bias up to $n\kappa$ in the aggregate. Unbiased input rounding removes the
bias, but its worst-case norm bound grows by $\kappa\sqrt d$. These norm increases can be reduced by
conditioning on the rounded vector's norm, at the cost of analyzing rejection and the resulting
bias~\citep{KLS21}. RGM leaves real inputs untouched until after noise is added and therefore needs
none of these corrections.

\FloatBarrier
\section{Sampling from the rounded Gaussian mechanism}
\label{sec:sampler}

In this section we show how to sample the grid index of RGM directly from its cdf using finitely many random bits and bound the resulting privacy overhead. We first prove that an $L$-bit sampler over a finite support with accurate cdf evaluations changes each draw by at most $2^{-L}$ times the support size in total variation, which translates into an additive term in the privacy profile of any algorithm using the sampler (including the distributed mechanism of Theorem~\ref{thm:dist}). We then present three on-the-fly samplers for real inputs, followed by a precomputed table and index for integer inputs.

The samplers apply to any real-valued query, in either the central or the distributed noise setting. Because RGM acts independently on each coordinate, we consider a single scalar coordinate $v\in\R$.
Each sampler receives the input measured in grid steps,
$v/\kappa$. It splits this value exactly into its integer part $\lfloor v/\kappa\rfloor$ and its
fractional part $f\in[0,1)$, samples an integer $k$ from the cdf
\[
  F_f(k)=\pr[\rd(f+Z/\kappa)\le k]=\Phi\big((k+1/2-f)/s\big),
\]
and returns the grid index $\lfloor v/\kappa\rfloor+k$, computed with integer arithmetic.
Note that there is no
intermediate floating-point sum of the input and the Gaussian noise. For integer inputs $f=0$ and
the cdf is the same for every draw.

\subsection{Accuracy and its privacy cost}
\label{sec:acc}\label{sec:acccost}

We now quantify the approximation error of our samplers and its privacy cost. We consider samplers that deterministically map an $L$-bit uniform random word $U\in\{0,\ldots,2^L-1\}$ to a finite integer support $\{a,\ldots,b\}$, so every output probability is a multiple of $2^{-L}$. Let $\widehat{\mathcal C}_k$ denote the number of words $U$ that produce an output at most $k$; the sampler's cdf at $k$ is then $2^{-L}\widehat{\mathcal C}_k$ (with $0=\widehat{\mathcal C}_{a-1}\le\cdots\le\widehat{\mathcal C}_b=2^L$). We call the sampler $L$-accurate if this cdf is close to the target cdf and the discarded tail mass is small. Formally, we define:
\begin{defnn}[$L$-accurate sampler]\label{defn:tabacc}
For a target distribution with cdf $F$, a sampler as defined above is \emph{$L$-accurate} if
$|2^{-L}\widehat{\mathcal C}_k-F(k)|\le2^{-L}$ for $a\le k<b$ and the probability mass in $F$ outside of
$[a,b]$ is at most $2^{-L}$.
\end{defnn}

We first bound the total variation distance between an $L$-accurate sampler and its ideal distribution.
\begin{lem}[Cdf approximation]\label{lem:tabtv}
An $L$-accurate sampler with $J=b-a+1$ support points has total variation distance at most
$J2^{-L}$ from its ideal distribution.
\end{lem}
\begin{proof}
We first clip the ideal variable to $[a,b]$, at a total variation cost of at most $2^{-L}$. Let
$e_k$ be the difference between the sampled and the clipped cdfs at $k$. Then the endpoint errors
vanish ($e_{a-1}=e_b=0$) and $|e_k|\le2^{-L}$ at the internal points $a\le k<b$ (since clipping preserves the cdf on $\{a,\ldots,b-1\}$). Therefore the total variation distance
between these two discrete distributions is
$\frac12\sum_{k=a}^b|e_k-e_{k-1}|\le\sum_{k=a}^{b-1}|e_k|\le(J-1)2^{-L}$. Thus the distance from
the ideal distribution is at most $J2^{-L}$ as claimed.
\end{proof}

Combining this bound with Lemma~\ref{lem:tv}, we can upper bound the overhead in $\de$ from replacing every draw
of an ideal algorithm by an $L$-accurate sampler (whose error bound holds uniformly over its input).
\begin{cor}[Privacy of the implementation]\label{cor:sampler}
Suppose an ideal algorithm uses at most $N$ scalar RGM draws, possibly with adaptively chosen inputs,
and has privacy profile bounded by $\de_{\mathrm{ideal}}(\ve)$. If each draw is replaced by an
$L$-accurate sampler with at most $J$ support points, uniformly over its input, then
\begin{equation}\label{eq:accountant}
 \de_{\mathrm{implemented}}(\ve)
 \le\de_{\mathrm{ideal}}(\ve)+(1+e^\ve)NJ2^{-L}.
\end{equation}
To keep the sampling contribution below $\de_{\mathrm{samp}}$ for all $\ve\le\ve_{\max}$, it
suffices that
\[
 L\ge\log_2\frac{N(1+e^{\ve_{\max}})J}{\de_{\mathrm{samp}}}.
\]
In particular, for $n$ parties contributing $d$ coordinates as in Theorem~\ref{thm:dist}, with
sum sensitivity $\Delta$ and $\mu=\Delta/(\sigma\sqrt n)$,
\begin{equation}\label{eq:samplerthm}
 \de(\ve)\le\de_\mu(\ve)+d\eta_{n,s}+(1+e^\ve)ndJ2^{-L}.
\end{equation}
\end{cor}
\begin{proof}
By Lemma~\ref{lem:tabtv}, the total variation error of each draw is at most $J2^{-L}$, uniformly
over its input. We couple the ideal and the implemented executions until their first differing
draw. Even with adaptive inputs, the executions differ with probability at most $NJ2^{-L}$.
Applying Lemma~\ref{lem:tv} we obtain~\eqref{eq:accountant}. The distributed
specialization~\eqref{eq:samplerthm} also uses Theorem~\ref{thm:dist}.
\end{proof}

An immediate practical implication of this result is that the ideal bound in~\eqref{eq:accountant}
can come from numerical composition, Poisson subsampling, or random-allocation accounting using
the Gaussian dominating pair, with the sampling error then added to that bound. For a single
centralized vector release we take $N=d$ and $\de_{\mathrm{ideal}}=\de_{\Delta/\sigma}$ (no
distributed error is incurred).

To satisfy the tail-mass condition of Definition~\ref{defn:tabacc} for RGM, we use the support $[-K,K]$ for the table of integer inputs ($f=0$) and $[-K,K+1]$ for the on-the-fly samplers, for every input (before adding back $\lfloor v/\kappa\rfloor$). The same radius $K$ suffices for both:
\begin{equation}\label{eq:radius}
  K\ge\left\lceil sz_L-\frac12\right\rceil,
  \qquad 2\Phi(-z_L)=2^{-L},\qquad z_{64}<9.1553,\quad z_{128}<13.1087.
\end{equation}
For $f\in[0,1)$, $\rd(f+Z/\kappa)$ lies below $-K$ only if $Z/\kappa<-K-1/2-f\le-K-1/2$, and above
$K+1$ only if $Z/\kappa\ge K+3/2-f>K+1/2$. Thus $[-K,K+1]$ contains $\rd(f+Z/\kappa)$ whenever
$|Z/\kappa|\le K+1/2$, and the discarded mass is at most $2\Phi(-(K+1/2)/s)\le2^{-L}$, as for integer inputs. With this radius, $J=2K+1$ for the table and $J=2K+2$ for the on-the-fly samplers, where $K$ grows only like $\sqrt L$.

\paragraph{Numerical example.}
As a quick numerical example, we take $d=10^6$, $n=10^4$, $C/\tau=1$, and $s=100$. The clipping
bound is then $C/\kappa=10^4$ grid steps and RGM increases the variance by a multiplicative factor
of about $1.0000083$ (Section~\ref{sec:practice}). For real inputs, $L=128$ gives $K=1311$ and $J=2624$. The sampler then
returns coordinates of magnitude at most $10\,000+1312=11\,312$, so a $28$-bit modulus suffices to decode the sum of all $10^4$ messages without wraparound.
At $\ve=5$, the increase in $\de$ due to finite sampling is below $1.2\cdot10^{-23}$, with a
still smaller contribution from distributed generation. Using $64$ bits would not keep the sampling
loss below $10^{-12}$ across the $10^{10}$ draws in this example. Finite-bit sampling can also
introduce a small additional bias (distinct from the much smaller ideal rounding bias in Lemma~\ref{lem:var}), which we bound in Appendix~\ref{sec:impl}.

\subsection{Three on-the-fly samplers}
\label{sec:target}\label{sec:otf}

We now describe three samplers that sample from $F=F_f$ on the fly for arbitrary real inputs (with $f=0$ for integer inputs). All three use inverse-transform sampling (cdf inversion): given a uniform $L$-bit word $U\in\{0,\ldots,2^L-1\}$, we form the cell midpoint $p=(U+1/2)2^{-L}$ and seek the least supported integer $k\in\{a,\ldots,b\}$ such that $p<F(k)$ (returning $b$ if $p\ge F(b-1)$). Under exact comparisons, the number of random words producing an output at most $k$ ($a\le k<b$) is
\[
  \mathcal C_k=\left\lceil2^LF(k)-\frac12\right\rceil.
\]
This finite-bit discretization introduces cdf error at most $2^{-L-1}$, leaving an equal budget of $2^{-L-1}$ for numerical error when deciding comparisons that are too close to separate.

To certify these comparisons without relying on unverified floating-point accuracy, we need only a primitive that computes \emph{certified interval enclosures} of $F(k)$ (and, for inversion, of $\Phi^{-1}(p)$) from exact inputs $f$, $s$, and $p$ at any working precision~\citep{HDHSH22}. We assume only that the enclosure width converges to $0$ as the precision grows. Given an initial working precision $w_0$, each comparison $p<F(k)$ starts at $w_0$ bits and doubles the precision until the enclosure lies strictly above or below $p$. If the enclosure still contains $p$ once its width is at most $2^{-L-1}$, a fixed tie-breaking rule decides the comparison, guaranteeing termination even at an exact tie. In Appendix~\ref{sec:impl} we prove that this keeps the total cdf error at most $2^{-L}$, as Definition~\ref{defn:tabacc} requires. In our Python implementation, these enclosures are supplied by the \texttt{Arb} ball-arithmetic library~\citep{Johansson17} with initial precision $w_0=64$ bits; for concreteness, we refer to \texttt{Arb} (with $w_0=64$) below and in the pseudocode (Appendix~\ref{sec:pseudocode}).

The three samplers differ only in how they locate $k$ while minimizing the number of certified comparisons:

\emph{Binary search} is the baseline: it bisects the entire support $\{-K,\ldots,K+1\}$, which takes about $\log_2 J$ certified cdf comparisons per draw.

\emph{Inversion} avoids searching the full support by computing a single certified enclosure of $f+s\Phi^{-1}(p)$ at the initial precision $w_0$ ($64$ bits in our implementation). Because the ideal output is the rounding of this quantity, the only candidates are the integers to which points of the enclosure round. Usually there is a single candidate and no cdf comparison is needed; otherwise, the sampler bisects among the candidates. Splitting off $\lfloor v/\kappa\rfloor$ beforehand keeps this calculation on the bounded fraction $f\in[0,1)$.

\emph{Guess-and-verify} avoids certified quantile evaluation by using a fast, uncertified floating-point Gaussian quantile to guess $k$ and accepting the guess if two certified cdf comparisons confirm $F(k-1)\le p<F(k)$. Otherwise, it doubles the search range until it brackets the answer and finishes with binary search. Usually the guess is right (two comparisons), and even a bad guess costs at most $O(\log K)$ comparisons without affecting correctness.

\subsection{Precomputation for integer inputs}
\label{sec:table}\label{sec:index}

We now describe how to exploit the fixed noise distribution of integer inputs with a precomputed table and
an index. We can store the cdf boundaries $\widehat{\mathcal C}_j$ as $L$-bit integers and reuse them for every draw, after
which sampling requires only random bits and a search through the table. Using certified \texttt{Arb} enclosures, the table builder computes the lower-half boundaries ($j<0$) via the \texttt{Count} routine (Algorithm~\ref{alg:table}), enforces monotonicity, and reflects them by symmetry. As we show in Appendix~\ref{sec:pseudocode}, the resulting table is $L$-accurate. Table~\ref{tab:build} reports the build time and memory footprint across scales. Standard $64$-bit floating-point arithmetic (\texttt{float64}) evaluates the cdf much
faster but does not meet Definition~\ref{defn:tabacc}; at $L=64$, the measured total variation distance between the \texttt{float64} and high-precision table distributions is $5.9\cdot10^{-14}$ at $s=10^3$ and $6.0\cdot10^{-11}$ at $s=10^6$, which repeated draws magnify. For integer inputs, the high-precision build
can be amortized.

\begin{table}[!htbp]\centering
\begin{tabular}{llrrrr}
\toprule
$L$ & $s$ & boundaries & float64 & certified & size\\
\midrule
$64$ & $10^3$ & $18\,310$ & $0.41$\,ms & $32$\,ms & $0.1$\,MiB\\
     & $10^6$ & $18\,310\,588$ & $101$\,ms & $32$\,s & $140$\,MiB\\
$128$ & $10^3$ & $26\,218$ & $0.28$\,ms & $92$\,ms & $0.4$\,MiB\\
      & $10^6$ & $26\,217\,252$ & $152$\,ms & $92$\,s & $400$\,MiB\\
\bottomrule
\end{tabular}
\caption{RGM table construction: time to evaluate the lower-tail cdf values used to form the
$2K$ boundaries. The columns compare \texttt{scipy}'s float64 \texttt{ndtr} with the certified
\texttt{Arb} counts of \texttt{Count} (Algorithm~\ref{alg:table}), which start at $64$ bits. Packing, storage, and index construction are excluded from timing; \emph{size}
is the memory occupied by the packed table.}
\label{tab:build}
\end{table}

To avoid searching the table on most draws, we add a prefix index that often determines the output from just the first $L_0$ random bits. For each of the
$2^{L_0}$ prefixes, we precompute whether every possible completion gives the same output. If so,
we store that output. Otherwise, we draw the remaining bits and finish with table search.
The index requires $2^{L_0}$ entries and preserves the table sampler's output distribution.
The expected number of random bits is
\[
  L_0+\pr[\text{remaining bits needed}](L-L_0),
\]
which is at most $L$.
A hierarchy of indices would refine this approach further, though for simplicity we use a single index.

\section{Performance evaluation}
\label{sec:runtime}

In this section we measure the per-sample running time of our RGM samplers and compare them with exact discrete Gaussian sampling and ordinary
floating-point Gaussian generation. We consider three scales (Tables~\ref{tab:runtime}, \ref{tab:runtime6}, and~\ref{tab:runtime9}): $s=10^3$, where a table fits in cache; $s=10^6$, where it requires main-memory access; and $s=10^9$, where a full table is impractical. We show that
for varying real inputs, inversion takes about $4\,\mu$s per draw at
every scale, while at $s=10^3$ a precomputed index brings integer-input table sampling
to about $11$\,ns.%

All timings are single-threaded runs on one Apple M4 Max core, with the finite-bit samplers drawing random bytes from \texttt{/dev/urandom} (a Fortuna-derived cryptographic generator targeting a $256$-bit security level on macOS). Our samplers are Python prototypes that call \texttt{Arb} for certified arithmetic (with \texttt{NumPy} arrays for table lookup). As exact discrete Gaussian baselines, we time both the reference Python implementation (\texttt{discretegauss.py}) of~\citet{CKS20}, which uses Python's built-in arbitrary-precision integers, and OpenDP's compiled Rust sampler~\citep{OpenDPLib}. The real-input rows use a fresh fractional input on every draw and include all input-dependent work, whereas the integer-input rows reuse precomputed tables (with or without an index). We report the total time and, at $s=10^3$ and $s=10^6$, also the time spent generating random bytes alone and their difference (\emph{rest}); additional protocol details appear in Appendix~\ref{sec:impl}.

\begin{table}[!htbp]\centering\small
\begin{tabular}{lrrr||rrr}
\toprule
 & \multicolumn{3}{c||}{unindexed} & \multicolumn{3}{c}{$+$ $20$-bit index, lazy bits}\\
\cmidrule(lr){2-4}\cmidrule(lr){5-7}
 & total & random & rest & total & random & rest\\
\midrule
\multicolumn{7}{l}{\emph{RGM, integer inputs}}\\
$L=64$, table search & $60.1$ & $16.5$ & $43.6$ & $11.0$ & $6.1$ & $4.9$\\
$L=128$ lazy low word, table search & $62.1$ & $16.6$ & $45.5$ & $10.4$ & $6.4$ & $4.0$\\
\midrule
\multicolumn{7}{l}{\emph{RGM, real inputs}}\\
$L=64$, binary search & $33\,500$ & $16.5$ & $33\,500$ & --- & --- & ---\\
$L=64$, inversion & $3\,950$ & $16.5$ & $3\,930$ & --- & --- & ---\\
$L=64$, guess-and-verify & $7\,170$ & $16.5$ & $7\,150$ & --- & --- & ---\\
$L=128$, binary search & $36\,500$ & $33.7$ & $36\,500$ & --- & --- & ---\\
$L=128$, inversion & $4\,120$ & $33.7$ & $4\,080$ & --- & --- & ---\\
$L=128$, guess-and-verify & $7\,460$ & $33.7$ & $7\,420$ & --- & --- & ---\\
\midrule
discrete Gaussian, exact~\citep{CKS20} & $55\,100$ & & & & & \\
discrete Gaussian, OpenDP~\citep{OpenDPLib} & $3\,800$ & & & & & \\
crypto bits $+$ \texttt{norm.ppf} (float) & $27.6$ & $16.5$ & $11.1$ & & & \\
\texttt{scipy.stats.norm.rvs} (not cryptographic) & $9.4$ & & & & & \\
\texttt{numpy} \texttt{Generator.normal} (not cryptographic) & $3.6$ & & & & & \\
\bottomrule
\end{tabular}
\caption{Nanoseconds per sample at $s=10^3$. The right-hand columns add a $20$-bit RGM index
and draw further bits only when needed. At $L=128$, table search draws the low $64$ bits only when the high $64$ bits match those of a boundary (\emph{lazy low word}). Dashes indicate that the index, which needs a fixed distribution, is not used for varying real inputs.
The random columns give the time to draw the bytes each sampler reads, measured over $10^7$
draws. The floating-point baselines are labeled by their source of randomness.}
\label{tab:runtime}
\end{table}

For varying real inputs, inversion takes $3.9$--$4.2\,\mu$s per draw across all three scales ($s=10^3, 10^6, 10^9$) and
guess-and-verify $7.1$--$7.5\,\mu$s, both with certified comparisons, whereas binary search takes $33$--$81\,\mu$s and grows with $\log J$.

At $s=10^3$ (Table~\ref{tab:runtime}), RGM's $20$-bit index resolves $99.3\%$ of integer-input draws without searching the table,
bringing table sampling to about $11$\,ns (from $60$--$62$\,ns without the index).
This speedup requires memory and preprocessing for the index and, naturally, does not apply to arbitrary varying fractional inputs.

\begin{table}[!htbp]\centering\small
\begin{tabular}{lrrr||rrr}
\toprule
 & \multicolumn{3}{c||}{unindexed} & \multicolumn{3}{c}{$+$ $24$-bit index, lazy bits}\\
\cmidrule(lr){2-4}\cmidrule(lr){5-7}
 & total & random & rest & total & random & rest\\
\midrule
\multicolumn{7}{l}{\emph{RGM, integer inputs}}\\
$L=64$, table search & $682$ & $17.6$ & $664$ & $231$ & $9.7$ & $221$\\
$L=128$ lazy low word, table search & $945$ & $18.0$ & $927$ & $391$ & $15.0$ & $376$\\
\midrule
\multicolumn{7}{l}{\emph{RGM, real inputs}}\\
$L=64$, binary search & $54\,600$ & $17.6$ & $54\,600$ & --- & --- & ---\\
$L=64$, inversion & $3\,930$ & $17.6$ & $3\,910$ & --- & --- & ---\\
$L=64$, guess-and-verify & $7\,070$ & $17.6$ & $7\,050$ & --- & --- & ---\\
$L=128$, binary search & $58\,500$ & $35.7$ & $58\,500$ & --- & --- & ---\\
$L=128$, inversion & $4\,100$ & $35.7$ & $4\,070$ & --- & --- & ---\\
$L=128$, guess-and-verify & $7\,370$ & $35.7$ & $7\,340$ & --- & --- & ---\\
\midrule
discrete Gaussian, exact~\citep{CKS20} & $62\,000$ & & & & & \\
discrete Gaussian, OpenDP~\citep{OpenDPLib} & $3\,960$ & & & & & \\
\bottomrule
\end{tabular}
\caption{Nanoseconds per sample at $s=10^6$, otherwise as Table~\ref{tab:runtime}. The index is $24$ bits ($80$\,MiB in total).}
\label{tab:runtime6}
\end{table}

At $s=10^6$ (Table~\ref{tab:runtime6}), the RGM table and its $24$-bit index occupy $140$\,MiB and
$80$\,MiB at $L=64$. Random memory access raises their per-draw cost, while real-input inversion and
guess-and-verify remain near their $s=10^3$ timings. The $24$-bit index also has $28.4\%$ ambiguous
prefixes (compared with $0.71\%$ for the $20$-bit index at $s=10^3$), so both the larger fraction of
fallbacks and the memory footprint reduce its benefit. At $s=10^9$ (Table~\ref{tab:runtime9}), the
precomputed $128$-bit RGM table would contain $2.6\cdot10^{10}$ boundaries and occupy about
$400$\,GiB, whereas all three real-input on-the-fly methods avoid that storage and keep constant memory across $s$.

\begin{table}[!htbp]\centering\small
\begin{tabular}{lr}
\toprule
 & total\\
\midrule
\multicolumn{2}{l}{\emph{RGM, real inputs}}\\
$L=128$, binary search & $81\,200$ \\
$L=128$, inversion & $4\,180$ \\
$L=128$, guess-and-verify & $7\,490$ \\
\midrule
discrete Gaussian, exact~\citep{CKS20} & $66\,400$ \\
discrete Gaussian, OpenDP~\citep{OpenDPLib} & $4\,100$ \\
\bottomrule
\end{tabular}
\caption{Nanoseconds per sample at $s=10^9$ and $L=128$, measured as in Table~\ref{tab:runtime}.
Only on-the-fly samplers are used at this scale.}
\label{tab:runtime9}
\end{table}

The exact discrete Gaussian algorithm of \citet{CKS20} samples using integer and rational arithmetic with no truncation error, but may consume arbitrarily many random bits (averaging $157$, $306$, and $462$ bits per draw in \texttt{discretegauss.py} at $s=10^3$, $10^6$, and $10^9$). Our samplers instead use a fixed number of bits at the cost of a bounded approximation error. We do not compare directly with the discrete Gaussian implementation in JAX Privacy~\citep{JAXPrivacyLib}: although it is vectorized and fast, it relies on floating-point arithmetic and its distributional correctness is not certified (see Appendix~\ref{sec:libraries}). We also include floating-point
Gaussian timings to show the cost of ordinary Gaussian generation (those routines do not implement
the discrete mechanisms studied here).

Because our benchmarked samplers are straightforward Python prototypes, the timings reflect both the algorithms and these implementation choices. We do not compile them, vectorize the on-the-fly samplers, or otherwise optimize them, leaving such improvements to specific applications. By contrast, OpenDP's compiled Rust sampler~\citep{OpenDPLib} (timed on vectors of $10^5$ coordinates) reflects substantial engineering effort, so its timings in Tables~\ref{tab:runtime}--\ref{tab:runtime9} are not a like-for-like comparison. Since sampling is independent across coordinates, our samplers also parallelize directly across cores. We intend to make the implementation used in this work publicly available in the near future.
\FloatBarrier

\section{Conclusions}
\label{sec:conclusions}

We demonstrated that a simple existing mechanism (rounding Gaussian noise to a fixed public grid) can replace the continuous Gaussian mechanism in both private federated learning and centralized settings, with minor additional costs in privacy, bias, and variance. Coordinate-wise rounding preserves the Gaussian dominating pair in every dimension, and independent local rounding adds only an exponentially small loss to $\de$, enabling modern composition and subsampling accounting with standard integer secure aggregation. Alongside this analysis, we gave efficient finite-bit samplers with formal privacy guarantees for both real inputs and inputs on the grid.

Our implementation suggests that certified RGM sampling is efficient even for real inputs, and it can be further optimized for specific applications. If even faster sampling is needed in private federated learning, each party can first round its clipped update toward zero onto a sufficiently fine grid and sample noise from an indexed table (Table~\ref{tab:runtime}). Such rounding does not increase the $\ell_2$ sensitivity, and its small discretization error is minor in practice given the many other sources of bias and variance, such as gradient clipping. We also note that the basic technique of certifying an $L$-accurate table sampler (with an optional prefix index) is not specific to RGM. The accuracy bound (Lemma~\ref{lem:tabtv}) and the coupling argument of Corollary~\ref{cor:sampler} rely only on certified enclosures of the target cdf and tail mass. Thus the same construction applies directly to other discrete mechanisms on a grid, including the discrete Gaussian~\citep{CKS20}, which also requires grid inputs.

\appendix

\section{Bias and variance of RGM}
\label{sec:varproof}

In this appendix we prove the bias and variance bounds for RGM used in Section~\ref{sec:bias}
and derive the exact moment formulas behind them.
We work in grid units, that is, with $\kappa=1$. Then $\sigma=s$ and
$Z\sim\Nor(0,s^2)$. For a general grid step the bias scales by $\kappa$ and the variance by
$\kappa^2$. We first prove Lemma~\ref{lem:var}, which gives the bias in closed form and bounds the bias and
the variance uniformly over the input.

\begin{proof}[Proof of Lemma~\ref{lem:var}]
We write $e(x)=\rd(x)-x$ for the rounding error. Away from the half-integer discontinuities, the
Fourier series of $e$ and $e^2$ are
\[
 e(x)=\sum_{\ell\ge1}\frac{(-1)^\ell}{\pi\ell}\sin(2\pi\ell x),\qquad
 e(x)^2=\frac1{12}+\sum_{\ell\ge1}\frac{(-1)^\ell}{\pi^2\ell^2}\cos(2\pi\ell x).
\]
Convolving with a Gaussian multiplies the $\ell$-th coefficient by $e^{-2\pi^2\ell^2s^2}$.
The resulting series converge absolutely and therefore can be integrated and differentiated term
by term. The first series gives~\eqref{eq:bias}. Using $\ell^2\ge\ell$ and $1/\ell\le1$ we then
get the geometric bound $|b_s(v)|\le\beta_s$.

For the second moment we expand $(Z+e(v+Z))^2$. By Gaussian integration by parts,
$\E[Ze(v+Z)]=s^2 b_s'(v)$ (equivalently, we can differentiate the Gaussian
convolution). Therefore
\begin{equation}\label{eq:allmoments}
 \E[(\RGM_{s,1}(v)-v)^2]
 =s^2+\frac1{12}+\sum_{\ell\ge1}(-1)^\ell
 \left(4s^2+\frac1{\pi^2\ell^2}\right)
 e^{-2\pi^2\ell^2s^2}\cos(2\pi\ell v).
\end{equation}
The variance is this expression minus $b_s(v)^2$. Thus, for every $s>0$,
\begin{equation}\label{eq:allvar}
 \left|\Var(\RGM_{s,1}(v))-s^2-\frac1{12}\right|
 \le \left(4s^2+\pi^{-2}\right)\frac{\om_s}{1-\om_s}+\beta_s^2.
\end{equation}
For $s\ge2$ the right side is at most $5s^2\om_s$, giving~\eqref{eq:varbound}.
\end{proof}

We note that at integer $v$ the bias vanishes and the correction in~\eqref{eq:allmoments} is an
alternating series with decreasing magnitudes. Thus the integer-input variance is strictly below
$s^2+1/12$. For other inputs it can lie above this value and therefore the real-input
comparison uses a two-sided bound.

For completeness, we also derive the variance of RRGM. Unbiased randomized rounding adds
conditional variance $\{v+Z\}(1-\{v+Z\})$, where $\{x\}=x-\lfloor x\rfloor$. Using the Fourier expansion
\[
 \{x\}(1-\{x\})=\frac16-\frac1{\pi^2}\sum_{\ell\ge1}\frac{\cos(2\pi\ell x)}{\ell^2}
\]
we obtain the RRGM variance
\[
 s^2+\frac16-\frac1{\pi^2}\sum_{\ell\ge1}
 \frac{e^{-2\pi^2\ell^2s^2}\cos(2\pi\ell v)}{\ell^2}.
\]
The bound stated in Section~\ref{sec:alternatives} follows from $\sum_{\ell\ge1}\ell^{-2}=\pi^2/6$.

\begin{figure}[!htbp]\centering
\includegraphics{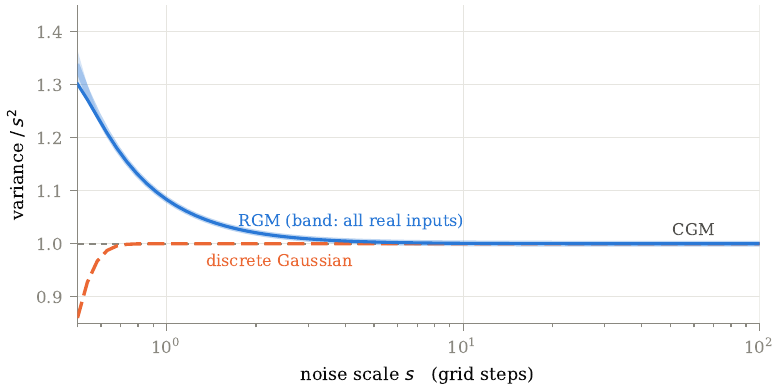}
\caption{Variance in grid units divided by $s^2$, as a function of the noise scale $s$ in grid
steps. The RGM line shows integer inputs; the shaded band bounds the variance over all real inputs
using~\eqref{eq:allvar}. The dithered Gaussian has variance $s^2+1/12$. The small-scale range is
included to show where rounding matters; our real-input application uses $s\ge2$. All mechanisms use
the same scale.}
\label{fig:varsigma}
\end{figure}

In Figure~\ref{fig:varsigma} we compare the variances at a common scale and show the uniform
real-input envelope from~\eqref{eq:allvar}.

\section{Comparison with distributed discrete Gaussian noise}
\label{sec:cmpdg}

In this appendix we compare the error term in Theorem~\ref{thm:dist} with the bound on sums of discrete Gaussians~\citep{KLS21}, working in grid units as in the proof of Theorem~\ref{thm:dist}.

Let $X_1,\ldots,X_n$ be independent discrete Gaussians of scale $s\ge1$ and let
$Z_n=\sum_iX_i$. Using the convolution estimate of~\citet{GMPW20}, Kairouz, Liu, and Steinke~\cite[Corollary~12]{KLS21} prove
\[
 D_{\pm\infty}\bigl(Z_n\|\Nor_\ZZ(0,ns^2)\bigr)
 \le5\sum_{k=1}^{n-1}e^{-2\pi^2s^2 k/(k+1)},
\]
where $\Nor_\ZZ(0,ns^2)$ is the discrete Gaussian of scale $s\sqrt n$ and $D_{\pm\infty}(P\|Q)=\sup_z|\log(P(z)/Q(z))|$.
Their resulting $d$-dimensional R\'enyi bound~\cite[Proposition~14]{KLS21}, for $v\in\ZZ^d$ and $\alpha>1$, is
\[
 D_\alpha(Z_n^{\otimes d}\|Z_n^{\otimes d}+v)
 \le\frac{\alpha\|v\|_2^2}{2ns^2}
     +10d\sum_{k=1}^{n-1}e^{-2\pi^2s^2 k/(k+1)}.
\]
The error here decays exponentially in the squared per-party scale, just as in
Theorem~\ref{thm:dist}. At the same time, the two arguments lead to different privacy bounds.
Whereas~\citet{KLS21} compare the sum to a discrete Gaussian in max-divergence and invoke its R\'enyi bound, we represent most of the output distribution as a post-processing of continuous Gaussian noise and use the continuous Gaussian privacy profile directly.

\section{Noise required in DP-SGD}
\label{sec:dpsgd}

In this appendix we compare the noise that RGM and the discrete Gaussian require in DP-SGD with Poisson subsampling. At each step, DP-SGD adds noise to the sum of the clipped gradients of a batch that includes every example independently with the same probability. We use the $20$ settings from published papers collected in~\citep{FS26}. For each setting we take the target $(\ve,\de)$, the sampling probability and the number of steps from this collection and find, for each mechanism, the smallest noise multiplier $\sigma/C$ that achieves the target. Here $C$ is the clipping norm, which is also the $\ell_2$ sensitivity of each step under zero-out adjacency. We do not consider random allocation, since no valid accounting is known for the discrete Gaussian in that setting.

\paragraph{Accounting.}
By Theorem~\ref{thm:highdim}, each step of DP-SGD with RGM noise is dominated by the Gaussian pair $\big(\Nor(0,\sigma^2),\Nor(C,\sigma^2)\big)$ for every grid step. Thus RGM can be accounted for in the same way as the Poisson-subsampled Gaussian mechanism, and we use the PLD accountant of the \texttt{dp\_accounting} library~\citep{Google20} (with pessimistic connect-the-dots discretization~\citep{DGKKM22} of step $10^{-4}$). For the discrete Gaussian we use RDP accounting. For inputs on the grid, the discrete Gaussian satisfies the RDP bound $\alpha C^2/(2\sigma^2)$ of the continuous Gaussian at every order $\alpha>1$~\cite[Theorem~14]{CKS20}. The tight RDP bound for Poisson subsampling~\cite[Theorem~34]{Steinke22} holds for any mechanism at integer orders (for both adding and removing an example) and depends on the mechanism only through its RDP at these orders. Therefore at integer orders the Poisson-subsampled discrete Gaussian satisfies the RDP bound of the Poisson-subsampled Gaussian~\citep{MTZ19}. We compose these bounds over all steps at the orders $\alpha=2,\dots,200$ and convert the result to $(\ve,\de)$ as in~\cite[Proposition~12]{CKS20}. We do not use fractional orders, since the subsampling bound relies on a binomial expansion that requires integer orders. This accounting is essentially the same as in~\cite[Sections~3.1.2 and~5]{Das25} and~\cite[Section~6.2]{KLS21}.
\paragraph{Variance.}
We compare the variances of the two mechanisms on the same grid, with the grid step equal to a tenth of the noise scale of RGM, that is, $s=10$ (for distributed generation, the noise scale of each share). The results for smaller grid steps are nearly identical. For RGM we use the largest variance over real inputs, which exceeds $\sigma^2$ by a factor of about $1+1/(12s^2)$ (Lemma~\ref{lem:var}). We omit the additive terms in $\de$ of RGM, since at $s=10$ the term in Theorem~\ref{thm:dist} is negligible and the sampling term in Corollary~\ref{cor:sampler} is below $10^{-16}$ for $L=128$, $\ve\le10.6$ and up to $10^{13}$ draws. For the discrete Gaussian we use its exact variance on the grid and assume that its inputs lie on the grid. This favors the discrete Gaussian, since rounding real inputs increases the sensitivity~\citep{KLS21}.

The resulting noise multipliers are listed in Table~\ref{tab:dpsgd}. Across the $20$ settings, the discrete Gaussian requires between $7.9\%$ and $58.5\%$ more variance than RGM (with a median of $11.8\%$). This is comparable to the gap for a single release without sampling at the same $(\ve,\de)$, which ranges from $6.1\%$ to $17.8\%$.

\begin{table}[!htbp]\centering\small
\renewcommand{\arraystretch}{1.1}
\begin{tabular}{rlcclrrrrr}
\toprule
& & & & & & \multicolumn{2}{c}{$\sigma/C$} & \multicolumn{2}{c}{extra variance (\%)}\\
\cmidrule(lr){7-8}\cmidrule(l){9-10}
& dataset & $\ve$ & $\de$ & rate & steps & RGM & \shortstack{discrete\\Gaussian} & Poisson & single\\
\midrule
1 & Fashion-MNIST & $3$ & $10^{-5}$ & $0.034$ & $1160$ & 1.801 & 1.922 & 13.8 & 15.2 \\
2 & CIFAR-10 (transfer) & $2$ & $10^{-5}$ & $0.041$ & $960$ & 2.675 & 2.875 & 15.4 & 16.1 \\
3 & CIFAR-10 & $3$ & $10^{-5}$ & $0.02$ & $1440$ & 1.314 & 1.392 & 12.2 & 15.2 \\
4 & DiF + UTKFace & $9.16$ & $10^{-6}$ & $0.0085$ & $7032$ & 0.749 & 0.778 & 7.9 & 11.1 \\
5 & iNaturalist-60k & $4.67$ & $10^{-6}$ & $0.00053$ & $56{,}250$ & 0.545 & 0.577 & 11.7 & 12.5 \\
6 & CheXpert & $8$ & $4.5\cdot10^{-6}$ & $0.018$ & $3000$ & 0.912 & 0.951 & 8.8 & 12.2 \\
7 & MIMIC-CXR & $8$ & $3.9\cdot10^{-6}$ & $0.016$ & $3000$ & 0.848 & 0.884 & 8.7 & 12.1 \\
8 & SST-2 & $6.7$ & $10^{-5}$ & $0.03$ & $660$ & 0.861 & 0.909 & 11.3 & 13.3 \\
9 & QNLI & $6.7$ & $10^{-5}$ & $0.019$ & $1040$ & 0.777 & 0.821 & 11.5 & 13.3 \\
10 & MNLI & $1.61$ & $2.5\cdot10^{-9}$ & $0.0051$ & $3920$ & 1.318 & 1.381 & 9.7 & 10.6 \\
11 & E2E NLG & $6$ & $10^{-5}$ & $0.003$ & $6560$ & 0.583 & 0.624 & 14.4 & 13.5 \\
12 & DART v1.1.1 & $6.8$ & $10^{-5}$ & $0.0041$ & $4880$ & 0.587 & 0.617 & 10.4 & 13.2 \\
13 & IMDb & $3.04$ & $10^{-5}$ & $0.0026$ & $39{,}000$ & 0.955 & 0.999 & 9.4 & 15.2 \\
14 & StackOverflow & $0.87$ & $10^{-6}$ & $0.00026$ & $192{,}250$ & 0.835 & 1.005 & 44.7 & 15.1 \\
15 & MNIST & $0.83$ & $10^{-5}$ & $0.0043$ & $3516$ & 1.336 & 1.426 & 13.9 & 17.8 \\
16 & Adult income & $10.2$ & $10^{-5}$ & $0.0087$ & $2052$ & 0.575 & 0.609 & 12.4 & 12.1 \\
17 & IMDb & $10.43$ & $10^{-5}$ & $0.02$ & $432$ & 0.589 & 0.639 & 17.7 & 12.0 \\
18 & MovieLens 1M & $10.61$ & $10^{-6}$ & $0.013$ & $1600$ & 0.638 & 0.663 & 8.0 & 10.7 \\
19 & ImageNet-1k & $4.6$ & $10^{-6}$ & $0.0008$ & $12{,}511$ & 0.532 & 0.563 & 11.9 & 12.5 \\
20 & ImageNet-1k & $71$ & $10^{-6}$ & $0.0008$ & $12{,}511$ & 0.266 & 0.335 & 58.5 & 6.1 \\
\bottomrule
\end{tabular}
\caption{Noise multiplier $\sigma/C$ required to achieve $(\ve,\de)$ in the DP-SGD settings of~\cite{FS26}, under Poisson subsampling with the given sampling probability (rate) and number of steps. RGM uses PLD accounting and the discrete Gaussian uses RDP accounting at integer orders. The extra variance of the discrete Gaussian over RGM is on a grid with $s=10$, and the last column gives it for a single release without sampling at the same $(\ve,\de)$.}
\label{tab:dpsgd}
\end{table}
\FloatBarrier

\section{Pseudocode for the samplers}
\label{sec:pseudocode}

In this appendix we give pseudocode for the samplers of Section~\ref{sec:sampler} and verify that the precomputed table is $L$-accurate. We work in grid units (so $\kappa=1$ and the scaled input $v$ is an exact rational, which holds for any floating-point input and power-of-two grid step): each sampler splits $v$ into $\lfloor v\rfloor$ and $f\in[0,1)$ with integer arithmetic, and reads $L$ random bits as $U\in\{0,\ldots,2^L-1\}$ with midpoint $p=(U+1/2)2^{-L}$. Every output decision uses either exact rational arithmetic or a certified \texttt{Arb} enclosure compared against $p$.

Algorithm~\ref{alg:compare} gives the certified comparison \texttt{Below} together with \texttt{Bisect} and \texttt{Search}. To preserve relative precision in the upper tail, \texttt{Below} encloses the smaller tail $\Phi(-|x|/s)$ (where $x=j+1/2-f$) starting at initial working precision $w_0$ ($64$ bits in our implementation) and subtracts it from $1$ exactly when $x>0$. If the enclosure still contains $p$ once its width is at most $2^{-L-1}$, it returns true when $F_f(j)\le1/2$ and false otherwise (the \emph{tie rule}, which is symmetric across the two tails; Appendix~\ref{sec:impl} proves this keeps the cdf error at most $2^{-L}$). Algorithm~\ref{alg:real} implements the three on-the-fly samplers (binary search, inversion, and guess-and-verify, where the float64 hint affects only running time except possibly on ties), and Algorithm~\ref{alg:table} gives the certified table, table search, and index for integer inputs.

\begin{algorithm}[!htbp]
\caption{Certified comparison and searches}\label{alg:compare}
\SetKwFunction{Below}{Below}\SetKwFunction{Search}{Search}\SetKwFunction{Bisect}{Bisect}
\SetKwProg{Fn}{function}{}{}
\KwIn{exact rational $f\in[0,1)$ and $p=(U+1/2)2^{-L}$ for the random word $U$; public $s$, $L$, initial precision $w_0$, and support $\{a,\ldots,b\}$}
\Fn{\Below{$j$}}{
 \tcp{decides whether $p<F_f(j)$, up to the tie rule}
 \lIf{$j<a$}{\Return $\mathsf{false}$}
 \lIf{$j\ge b$}{\Return $\mathsf{true}$}
 $x\gets j+1/2-f$\tcp*{exact rational arithmetic}
 \For{$w=w_0,2w_0,4w_0,\ldots$}{
  $G\gets$ \texttt{Arb} enclosure of $\Phi(-|x|/s)$ at $w$ bits\tcp*{the smaller tail}
  $I\gets G$ if $x\le0$, and $I\gets1-G$ (exactly) otherwise\tcp*{an enclosure of $F_f(j)$}
  \lIf{$I$ lies entirely above $p$}{\Return $\mathsf{true}$}
  \lIf{$I$ lies entirely below $p$}{\Return $\mathsf{false}$}
  \lIf{$I$ has width at most $2^{-L-1}$}{\Return $(x\le0)$\tcp*[f]{tie rule}}
 }
}
\BlankLine
\Fn{\Bisect{$\ell,r$}}{
 \tcp{given a false comparison at $\ell$ and a true one at $r$; returns $r$ once $r=\ell+1$}
 \While{$r-\ell>1$}{
  $c\gets\lfloor(\ell+r)/2\rfloor$\;
  \leIf{\Below{$c$}}{$r\gets c$}{$\ell\gets c$}
 }
 \Return $r$\;
}
\BlankLine
\Fn{\Search{$h$}}{
 \tcp{$h$: a guess of the output}
 $r\gets\min(b,\max(a,h))$ and $\ell\gets r-1$\;
 \uIf{\Below{$\ell$}}{
  repeat $r\gets\ell$ and $\ell\gets\max(a-1,r-2^i)$ for $i=0,1,2,\ldots$ until $\neg$\Below{$\ell$}\;
 }
 \ElseIf{$\neg$\Below{$r$}}{
  repeat $\ell\gets r$ and $r\gets\min(b,\ell+2^i)$ for $i=0,1,2,\ldots$ until \Below{$r$}\;
 }
 \Return \Bisect{$\ell,r$}\;
}
\end{algorithm}

\begin{algorithm}[!htbp]
\caption{On-the-fly samplers}\label{alg:real}
\SetKwFunction{Search}{Search}\SetKwFunction{Bisect}{Bisect}
\KwIn{input $v$ in grid steps, as an exact rational; public $s$, $L$, $K$, and initial precision $w_0$; a method}
\KwOut{$\lfloor v\rfloor+k$ with $k$ in the support $\{a,\ldots,b\}=\{-K,\ldots,K+1\}$}
$f\gets v-\lfloor v\rfloor$ by integer arithmetic, and draw $L$ random bits as $U$\;
\Switch{the method}{
 \uCase{binary search}{
  $k\gets$ \Bisect{$a-1,b$}\;
 }
 \uCase{inversion}{
  $[y^-,y^+]\gets$ \texttt{Arb} enclosure of $f+s\,\Phi^{-1}(p)$ at $w_0$ bits\;
  $\ell\gets\min(b-1,\max(a-1,\rd(y^-)-1))$ and $r\gets\min(b,\max(a,\rd(y^+)))$\;
  $k\gets$ \Bisect{$\ell,r$}\tcp*{usually $r=\ell+1$ and no comparison is needed}
 }
 \Case{guess-and-verify}{
  $k\gets$ \Search{$\rd(f+s\,\widetilde\Phi^{-1}(p))$}\tcp*{$\widetilde\Phi^{-1}$: float64 quantile, from the smaller tail}
 }
}
\Return $\lfloor v\rfloor+k$\;
\end{algorithm}

\begin{algorithm}[!htbp]
\caption{Certified table, table search and index for integer inputs}\label{alg:table}
\SetKwFunction{Count}{Count}
\SetKwProg{Fn}{function}{}{}
\KwIn{public $s$, $L$, $K$, and initial precision $w_0$}
\Fn{\Count{$j$}}{
 \tcp{for $j<0$: the number of words $U$ with $p<F_0(j)$, counting a tied word as below}
 \For{$w=w_0,2w_0,4w_0,\ldots$}{
  $Y\gets$ \texttt{Arb} enclosure of $2^L\Phi((j+1/2)/s)-1/2$ at $w$ bits\;
  \lIf{$\lceil Y\rceil$ is a single integer $c$}{\Return $c$}
  \lIf{$Y$ has width at most $1/2$}{\Return $i+1$ for the integer $i\in Y$\tcp*[f]{tie rule}}
 }
}
\BlankLine
\textbf{Table.} $\widehat{\mathcal C}_{-K-1}\gets0$, and for $j=-K,\ldots,-1$ in turn
$\widehat{\mathcal C}_j\gets\max(\widehat{\mathcal C}_{j-1},{}$\Count{$j$}$)$\;
$\widehat{\mathcal C}_j\gets2^L-\widehat{\mathcal C}_{-j-1}$ for $j=0,\ldots,K$ (so $\widehat{\mathcal C}_K=2^L$)\;
restrict the support to $\{-K',\ldots,K'\}$ (so $\widehat{\mathcal C}_{-K'-1}=0$ and $\widehat{\mathcal C}_{K'}=2^L$), where $-K'$ is the least $j$ with $\widehat{\mathcal C}_j>0$\;
\textbf{Table search.} Draw $U$ and return the least $k\in\{-K',\ldots,K'\}$ with $U<\widehat{\mathcal C}_k$, by binary search\;
\textbf{Index.} For each $L_0$-bit prefix, store $k$ if every completion of the prefix gives the same
output $k$ of the underlying sampler. To sample, draw the first $L_0$ bits and return the stored $k$ if
there is one; otherwise draw the remaining bits and run the underlying sampler\;
\end{algorithm}

Each table entry is within one count of $2^LF_0(j)$. Off ties
$\widehat{\mathcal C}_j=\lceil2^LF_0(j)-1/2\rceil$, and a tie gives $i+1$ with
$|2^LF_0(j)-1/2-i|\le1/2$, so $2^LF_0(j)\le i+1\le 2^LF_0(j)+1$. The running maximum keeps this bound, since an entry that it raises
satisfies $2^LF_0(j)-1\le\widehat{\mathcal C}_j\le2^LF_0(j-1)+1<2^LF_0(j)+1$. Moreover, since $2^LF_0(-1)-1/2<2^{L-1}-1/2$ and the tie width is at most $1/2$, we have $\widehat{\mathcal C}_{-1}\le2^{L-1}\le\widehat{\mathcal C}_0$, so the mirror remains nondecreasing and keeps the error bound
because $F_0(j)=1-F_0(-j-1)$. Similarly, since $2^LF_0(j)-1/2>-1/2$ and the tie width is at most $1/2$, any integer $i\in Y$ satisfies $i\ge0$, so a tie never returns $0$. Therefore $2^LF_0(-K'-1)\le1/2$ (if $K'=K$, by~\eqref{eq:radius}), and the two dropped tails have mass at most $2F_0(-K'-1)\le2^{-L}$. Thus the
table is $L$-accurate.

\FloatBarrier
\section{Implementation details and sampler analysis}
\label{sec:impl}

In this appendix we collect the implementation details behind Sections~\ref{sec:sampler} and~\ref{sec:runtime}, working in grid units (so $Z$ has scale $s$). We state our randomness and numerical-arithmetic assumptions, prove that the certified comparisons and tie rule keep the cdf error at most $2^{-L}$, bound the extra bias and second-moment error from finite-bit sampling, and give the benchmark protocol.

\paragraph{Randomness and observable execution.}
Our distributional guarantees assume independent uniform random bits. The code uses
\texttt{/dev/urandom}, which gives a computational privacy guarantee under the generator's security assumption. We note that using a fixed number of bits does not make the sampler
constant-time, since its branches depend on the random bits and, for real inputs, on the private
fractional part. Our guarantees concern the released value; protecting observable running time or memory accesses requires separate side-channel analysis~\citep{AwanRao23}.

\paragraph{Numerical evaluation.}
Every enclosure is computed by \texttt{Arb} from the exact rational $f$, the exact value of the floating-point scale $s$, and the exact dyadic rational $p$ (even when its numerator exceeds the working precision), with \texttt{Arb}'s ball arithmetic accounting for all conversion and rounding errors. Only the float64 hint of guess-and-verify is uncertified, and it affects only running time except possibly on ties.

\paragraph{Comparisons close to a cdf boundary.}
Interval refinement cannot separate $p$ from $F_f(j)$ when they are equal, so every comparison stops once the interval width is at most $\zeta=2^{-L-1}$ and applies the tie rule of Appendix~\ref{sec:pseudocode}. We now show that this keeps the cdf error at most $2^{-L}$.

We call the result of a comparison \emph{true} if it says $p<F_f(j)$ and \emph{false} otherwise.
When $p$ is inside an interval of width at most $\zeta$, either choice satisfies
\[
 \text{true at }j\ \Longrightarrow\ p\le F_f(j)+\zeta,
 \qquad
 \text{false at }j\ \Longrightarrow\ p\ge F_f(j)-\zeta.
\]
The implications also hold when the interval excludes $p$ and the comparison is decided exactly.

The search maintains a lower endpoint with a false comparison and an upper endpoint with a true
comparison (for inversion, the ends of the candidate range, whose comparisons are known
exactly). Each bisection shrinks this bracket until its endpoints are consecutive integers
$r-1,r$, and the sampler returns $r$. Note that this requires no monotonicity of the approximate
comparisons, since the endpoint signs alone suffice. Because the true cdf is increasing,
for every internal $k\in\{a,\ldots,b-1\}$ (so $r\le k$ gives $r<b$ and $r>k$ gives $r-1\ge a$, avoiding the boundary cases $j<a$ and $j\ge b$ of \texttt{Below}) we have
\[
 r\le k\ \Longrightarrow\ p\le F_f(k)+\zeta,
 \qquad
 r>k\ \Longrightarrow\ p\ge F_f(k)-\zeta.
\]
Equivalently, $p<F_f(k)-\zeta\implies r\le k\implies p\le F_f(k)+\zeta$. Since $\#\{U:p\le c\}\le2^Lc+1/2$ for $c\ge0$ and $\#\{U:p<c\}\ge2^Lc-1/2$ for $c\le1$, these implications give
$2^L(F_f(k)-\zeta)-1/2\le\widehat{\mathcal C}_k\le2^L(F_f(k)+\zeta)+1/2$. Thus the cdf error is at
most $2^{-L-1}+\zeta=2^{-L}$.
By Lemma~\ref{lem:tabtv} and the tail bound, the total variation
distance is then at most $J2^{-L}$.

As the precision increases, the \texttt{Arb} interval converges to the true cdf value and eventually either excludes
$p$ or becomes narrower than $\zeta$, so every comparison terminates (including at an exact tie) without drawing additional random bits.

\paragraph{Bias and second moments.}
Finite-bit sampling can add bias beyond the ideal bound in Lemma~\ref{lem:var}. We bound it by
separating the effect of truncating the tails from the error in the probabilities inside the
retained range. Let $W=\rd(f+Z)$ be the ideal output in grid units, before the integer part is added back, and $\widehat W$ the sampler's output on
$[a,b]$. We also write $B=\max\{|a|,|b|\}$ and $t=(J-1)2^{-L}$. The proof of
Lemma~\ref{lem:tabtv} gives $\TV(\widehat W,\operatorname{clip}_{[a,b]}W)\le t$ and therefore
\[
 |\E[\widehat W]-\E[W]|\le2Bt+\E\big[|W-\operatorname{clip}_{[a,b]}W|\big],
\]
\[
 |\E[\widehat W^2]-\E[W^2]|\le B^2t+
 \E\big[|W^2-(\operatorname{clip}_{[a,b]}W)^2|\big].
\]
The first term in each bound accounts for the cdf approximation (since $\widehat W\in[-B,B]$ and $\widehat W^2\in[0,B^2]$) and the second for the clipping.
For the real-input support $[-K,K+1]$, clipping requires $|Z|>K$ and
$|W-\operatorname{clip}W|\le(|Z|+3/2)\mathbf1_{\{|Z|>K\}}$. In particular, for $z=K/s$,
\[
 |\E[\widehat W]-\E[W]|\le2(K+1)(J-1)2^{-L}+2s\varphi(z)+3\Phi(-z).
\]
The ideal rounding bias must be added to this bound, and for an $n$-party aggregate in original units we multiply by $n\kappa$. We bound the second-moment tail similarly using Gaussian tail moments.
In the setting of the numerical example in Section~\ref{sec:acc}, the finite-sampling contribution to the aggregate bias
is below $2.2\cdot10^{-32}\tau$ per coordinate. Although this exceeds the ideal
rounding bias at $s=100$, both are negligible on the scale of the Gaussian noise.

\paragraph{Benchmark protocol.}
Each real-input RGM
entry in the tables is the median of three runs of $5000$ draws each. Real-input RGM is evaluated on $5000$ distinct inputs in $[-1/2,1/2)$ (in grid steps, each an exact multiple of $2^{-20}$) with fresh random bytes on each repetition. We prepare the input vector and the public range before timing, but include
the conversion of each private input and all arithmetic that depends on it. We time random-byte
generation separately over $10^7$ draws, since the shorter batches give unstable measurements of
this small cost.

At $s=10^3$ and $s=10^6$ each table row is the median of three runs of $10^7$ draws, and so is each
floating-point reference at $s=10^3$.
The reference Python discrete Gaussian (\texttt{discretegauss.py}) used $2\cdot10^4$ draws at every scale, and OpenDP (\texttt{opendp 0.17.0}, over \texttt{i64} vectors) used the median of three calls on vectors of $10^5$ zeros at every scale.

\section{Noise generation in differential privacy libraries}
\label{sec:libraries}

In this appendix we summarize how public differential privacy libraries generate Gaussian noise, what is proved about the values they release, and how those approaches compare with our samplers.

\paragraph{Exact discrete noise.}
OpenDP~\citep{OpenDPLib} does not sample continuous noise for its Laplace and Gaussian mechanisms. For a real input, it rounds the input to the nearest multiple of $2^k$, adds $2^k$ times a discrete Laplace or discrete Gaussian sample of scale $\sigma2^{-k}$ (drawn exactly using the rational-arithmetic algorithms of~\citet{CKS20}), and rounds the result to the nearest double (which is post-processing). The input rounding is charged to the sensitivity, adding $(2^k-2^{-1074})\sqrt d$ to the $\ell_2$ sensitivity in $d$ dimensions; by default $k=-1074$ (where $2^k$ is the smallest positive double), so every double lies on the grid and the charge is zero. The privacy guarantee of the Gaussian mechanism is the zCDP
bound of the discrete Gaussian~\citep{CKS20}, and exact sampling may consume an unbounded number of random bits. By contrast, RGM retains the Gaussian dominating pair without rounding the input, and our samplers use a fixed number of random bits at the cost of the additive term in Corollary~\ref{cor:sampler}.

\paragraph{Exact rounding of continuous noise.}
Tumult Core, the library underlying Tumult Analytics~\citep{TumultGaussian}, uses the interval-refinement approach of~\citet{HDHSH22}. Random bits successively narrow an interval
containing a uniform point in $[0,1]$, while certified inverse-cdf calculations in \texttt{Arb} ball arithmetic continue until every point in the interval rounds to the same float. With
convergent enclosures, this samples the analytic Gaussian followed by floating-point rounding and
inherits its privacy guarantee by post-processing, using an almost surely finite, though unbounded, number of random bits. Our samplers use the same principle to determine
the output, but target a chosen public uniform grid instead of the floating-point grid and
use at most $L$ random bits.

\paragraph{Approximation in total variation.}
Google's C++ Gaussian sampler uses rejection sampling to approximate a scaled, centered
binomial distribution~\citep{GoogleNoiseCode,GoogleNoise20}. Before adding noise, the mechanism rounds the input to a public power-of-two lattice, and the general recipe of~\citet{GoogleNoise20} charges this rounding to the sensitivity. Its analysis bounds both the sampling error relative to the binomial and the binomial's total variation distance from an analytic Gaussian discretized on the same lattice. Our use of total variation to transfer privacy guarantees follows the same principle (uniform error $\eta$ adds at most $(1+e^\ve)\eta$ to the ideal privacy profile), but we sample the rounded Gaussian directly without rounding the input and control the error through $L$. The Google
report leaves additional errors in proposal and acceptance sampling unquantified (Remark~8), so
its distributional approximation bounds alone do not certify the full floating-point
implementation~\citep{GoogleNoise20}.

\paragraph{Floating-point noise.}
Opacus~\citep{Opacus21}, TensorFlow Privacy~\citep{TFPrivacyLib}, and JAX Privacy~\citep{JAXPrivacyLib}
add floating-point Gaussian noise from the standard generators of their frameworks. JAX Privacy also
offers an optional path that rounds clipped gradients to an integer grid and adds discrete Gaussian
noise using a fast, vectorized sampler. Because that sampler relies on floating-point arithmetic,
however, its distributional correctness is not certified. Diffprivlib~\citep{Diffprivlib19} and the secure mode of Opacus instead compute the noise as a
normalized sum of several independent Gaussian samples, as suggested by~\citet{HolohanBraghin21} to
make the attack of~\citet{JMRO22} computationally harder. For their floating-point Gaussian paths,
the privacy analysis in these libraries is that of the ideal Gaussian mechanism (and~\citet{HDHSH22}
give precision-based attacks on the hardened samplers of Diffprivlib).

\FloatBarrier
\printbibliography
\end{document}